%% file: main.tex
\documentclass[10pt,letterpaper]{article}

\usepackage[T1]{fontenc}
\usepackage[utf8]{inputenc}
\usepackage{amsmath,amssymb}
\usepackage{newtxtext,newtxmath}
\usepackage[letterpaper,textwidth=5.5in,textheight=9in,top=1in,footskip=30pt]{geometry}
\usepackage[final]{microtype}
\usepackage{xcolor}
\usepackage{graphicx}
\usepackage{booktabs}
\usepackage{tabularx}
\usepackage{array}
\usepackage{multirow}
\usepackage{caption}
\usepackage{subcaption}
\usepackage[section]{placeins}
\graphicspath{{p4/figures/}}


\usepackage{siunitx}
\usepackage{listings}
\lstdefinestyle{json}{basicstyle=\ttfamily\scriptsize,frame=lines,framerule=0.4pt,
  breaklines=true,columns=fullflexible,showstringspaces=false,keepspaces=true,
  aboveskip=4pt,belowskip=2pt}

\usepackage{titlesec}
\titleformat{\section}{\normalfont\large\bfseries}{\thesection}{1em}{}
\titleformat{\subsection}{\normalfont\normalsize\bfseries}{\thesubsection}{1em}{}
\titlespacing*{\section}{0pt}{10pt plus 3pt minus 2pt}{4pt}
\titlespacing*{\subsection}{0pt}{7pt plus 2pt minus 2pt}{2pt}
\titleformat{\subsubsection}{\normalfont\normalsize\bfseries}{\thesubsubsection}{1em}{}
\titlespacing*{\subsubsection}{0pt}{6pt plus 2pt minus 2pt}{2pt}

\usepackage[numbers,sort&compress]{natbib}
\usepackage[hidelinks]{hyperref}
\usepackage{xurl}
\newcommand{\code}[1]{\texttt{#1}}

\newcommand{\papertitle}{Verifiable State-Machine Plans for\\[3pt] Small Language Model Agents}

\newcommand{\authorbox}[1]{%
  \makebox[0.32\textwidth][c]{%
    \begin{tabular}[t]{@{}c@{}}#1\end{tabular}}%
}

\makeatletter
\renewcommand{\maketitle}{%
  \thispagestyle{plain}%

  \vbox{\hsize\textwidth\linewidth\hsize
    \hrule height 4pt
    \vskip 0.25in
    \centering
    {\LARGE\bfseries \papertitle\par}
    \vskip 0.29in
    \hrule height 1pt
    \vskip 0.09in
  }

  \vskip 0.25in

  {\centering

   \authorbox{\bfseries Ahmed Elsheikh\\
     University of East London\\
     Ain Shams University}%
   \authorbox{\bfseries Zachary Land\\
     Imperial College London}%
   \authorbox{\bfseries Ahmed Samir\\
     Monta AI}\par

   \vskip 0.2in

   \authorbox{\bfseries Rem Collier\\
     University College Dublin}%
   \authorbox{\bfseries Omar Bayomie\textsuperscript{*}\\
     University College London\\
     University College Dublin\\
     \texttt{ucbeoba@ucl.ac.uk}}\par
  }

  \vskip 0.3in

  \begingroup
    \renewcommand{\thefootnote}{\fnsymbol{footnote}}
    \footnotetext[1]{Corresponding author: Omar Bayomie.
    Email: \texttt{ucbeoba@ucl.ac.uk}.}
  \endgroup

  \begingroup
    \renewcommand{\thefootnote}{}
    \footnotetext{Preprint. Under review.}
  \endgroup
}
\makeatother

\renewenvironment{abstract}{%
  \vskip 0.075in\centerline{\large\bfseries Abstract}\vspace{0.5ex}%
  \begin{list}{}{\setlength{\leftmargin}{0.5in}\setlength{\rightmargin}{0.5in}\setlength{\parsep}{0pt}}\item\relax}
  {\end{list}\vskip 0.1in}

\begin{document}
\maketitle

\input{p4/sections/00_abstract}
\input{p4/sections/01_introduction}
\input{p4/sections/02_background}
\input{p4/sections/03_plan_layer}
\input{p4/sections/04_setup}
\input{p4/sections/06_frontier}
\input{p4/sections/05_repairs}
\input{p4/sections/07_small}
\input{p4/sections/08_cost}
\input{p4/sections/09_dts}
\input{p4/sections/10_limitations}
\input{p4/sections/11_conclusion}
\section*{Acknowledgements}
This work was funded by Vyssen. The authors gratefully acknowledge Vyssen for its financial support of this research.

\section*{Declaration of generative AI and AI-assisted technologies in the writing process}
During the preparation of this work, the authors used Claude (Anthropic) for grammatical correction and language editing. After using this tool, the authors reviewed and edited the content as needed and take full responsibility for the content of the published article.
\bibliographystyle{unsrtnat}
\bibliography{p4/refs}

\end{document}

%% file: p4/sections/00_abstract.tex
\begin{abstract}
Language-model agents usually perform tool calls sequentially. Each call appends to the context, and each decision is a new chance to err, with no way to inspect the agent's reasoning before it acts. We study an alternative in which the model writes its tool calls as a state machine. The plan language has a finite set of states, with one tool call per state and no mutable variables. A deterministic validator checks each plan before any tool runs, and deterministic code executes it. We ask whether this plan layer makes small open-weight models viable tool operators, and whether their remaining shortfalls, malformed plans and tasks too hard for them to plan, can be repaired. On a simulated industrial fermentation, the answer is yes for Qwen2.5-14B on everyday operating and monitoring tasks, and no for Qwen2.5-7B. For three Claude models, state-machine plans cut model calls by 39--45\% with no loss in task completion. Served on a single GPU, with four repair rules applied in code, the 14B model completed every run of five everyday operating tasks. On six monitoring tasks, it significantly outperformed its own stepwise operation, completing 28 of 30 runs with state-machine plans and 16 of 30 with stepwise tool calls ($p = 0.0009$). Stepwise, the 14B model failed mostly by misjudging a comparison, which a state-machine plan leaves to deterministic code. The 7B model completed fewer tasks with plans than without, mostly because its plans were valid but wrong. A small model can also make Opus less expensive to use: Opus works out the procedure once, and the small model carries it out. On five scenarios built to test the limits of the plan language, the 14B model solved none on its own. Executing plans written once by Claude Opus 4.8, it solved 11 of 15 runs (9 with our first prompt), at less than a sixth of the runtime cost of Opus per solved run. Finally, we outline a workflow for regulated manufacturing in which a model drafts the procedure, code tests it, and people sign it. 
\end{abstract}

%% file: p4/sections/01_introduction.tex
\section{Introduction}
\label{sec:intro}

Language models are increasingly used as agents that operate external tools. The prevailing pattern~\cite{xu2023rewoo,kim2024llmcompiler} follows ReAct~\cite{yao2023react}: the model interleaves reasoning with actions and decides on one action at a time. We refer to this pattern as stepwise operation. Each decision is a separate model call, conditioned on the task and on every earlier action and observation. Each is also an independent judgement. To stop a loop at the right point, the model must compare every new observation with its goal, and one misjudged comparison ends the task too early or carries it past its goal. The number of model calls grows with the number of actions, and the number of input tokens grows quadratically with it, because each call re-reads a longer context~\cite{xu2023rewoo}. Stepwise agents are also prone to repeating earlier actions without making progress~\cite{yao2023react,kim2024llmcompiler}. Finally, the procedure such an agent follows exists only as it unfolds. It cannot be inspected, tested or approved before the agent acts.

Several systems let one model output cover many tool calls. ReWOO~\cite{xu2023rewoo} has the model write a complete blueprint of tool calls before any tool runs. Workers then execute the calls and a solver composes the answer. On HotpotQA, this separation reduced token use several-fold. The structure of a ReWOO plan is fixed before any tool runs, and its authors note that a planner with little knowledge of the environment must enumerate every possible course of action. LLMCompiler~\cite{kim2024llmcompiler} expresses the plan as a directed acyclic graph of function calls and executes independent calls in parallel. Where the course of execution depends on intermediate results, it returns to the model to replan. CodeAct~\cite{wang2024codeact} lets the model write executable Python, so that loops and conditionals over tool results fit into a single action and fewer interactions are needed. Programs in a general-purpose language are, however, unrestricted. Whether such a program terminates, or which tools it will call, cannot in general be decided before it runs (Section~\ref{sec:finite}). StateFlow~\cite{wu2024stateflow} models a task-solving process as a finite set of states, with transitions decided by rules or by the model. With GPT-3.5, it reports higher success rates than ReAct on two benchmarks at a fraction of the inference cost. Its state machines are designed by people for each task, and a state typically prompts the model with its own instruction before a tool or the environment is called. Its authors name the construction of such machines by the model itself as an open direction. More broadly, Kambhampati et al.~\cite{kambhampati2024llmmodulo} argue that language models cannot verify their own plans, and that candidate plans should instead be checked by external, sound verifiers.

Small language models are an attractive alternative to frontier models for such agents. Belcak et al.~\cite{belcak2025small} argue that small models are sufficiently capable, operationally more suitable and more economical for most of the calls an agent makes. In their view, those calls are narrow, repetitive and bound to strict formats. A small open-weight model can also run on a single GPU inside a site's own network, frozen at one version. This suits industries such as pharmaceutical manufacturing (Section~\ref{sec:dts}), in which changes to a computerised system follow a formal change procedure~\cite{ec2014partII}. In such settings, the procedures a small model writes need to be checkable before they run. Its errors need to be caught by code rather than by another model.

In this work, we ask whether a checkable state-machine plan layer makes small language models viable tool operators, and whether their remaining shortfalls can be repaired. By viable we mean that the model completes the operating tasks we evaluate as often as a frontier model, at a lower run-time cost per completed task than that model operating stepwise. The plan layer consists of a plan language, a validator and an executor. The model writes its procedure as a state machine in one tool call, the validator checks it before any tool runs, and the executor runs it without further model calls. This differs from StateFlow in that the model writes the machine, from CodeAct in that the language is restricted to finite control, and from ReWOO and LLMCompiler in that one plan can branch and loop on observed values. For a small model, the separation also changes who makes each decision: the model states a condition once, and code evaluates it at every step.

We evaluate the plan layer on a simulated industrial penicillin fermentation that agents operate through 48 tools. The simulation serves as a test of operating competence, not as an object of study. Three Claude models, Haiku 4.5, Sonnet 4.6 and Opus 4.8, provide a frontier reference. Two open-weight models, Qwen2.5-7B and Qwen2.5-14B, run on one rented GPU. With plans, Qwen2.5-14B completed every core task at a lower run-time cost per completed task than any Claude model operating stepwise, and at about the cost of Haiku when Claude also plans, and on repeated monitoring decisions plans raised its completion from 16 to 28 of 30 runs.

%% file: p4/sections/02_background.tex
\section{Background}
\label{sec:background}

Current language models are Transformers~\cite{vaswani2017attention}. Pre-trained on large text corpora, they perform a new task from an instruction or from a few examples, without any update to their weights~\cite{brown2020language}. A model becomes an agent when a program offers it tools, each declared by a name, a description and a specification of its arguments~\cite{kim2024llmcompiler}. The model replies with an answer or a request to call a tool, and the program runs the tool, appends the result to the conversation and calls the model again~\cite{yao2023react}.

We call one request to the model, together with its reply, a model call, and we write $R$ for the number of model calls a task requires. In stepwise operation, a task that needs $n$ tool calls requires $n+1$ model calls, one for each action and one for the final answer. Every call re-sends the system prompt, the tool definitions and the full history of the task.  When the model writes the whole procedure in its first reply and code executes it, the task requires two model calls. The first writes the plan and the second reports the result, independent of the number of steps. More calls are needed only when the plan must be revised.

We use the term frontier model for a large proprietary model that its provider serves over an API. Belcak et al.~\cite{belcak2025small} define a small language model by its deployment, as one that fits on a common consumer device and serves a single user with practical latency. They regard most models below 10 billion parameters as small. We use the term for open-weight models served on a single GPU. Our small models are Qwen2.5-7B-Instruct and Qwen2.5-14B-Instruct~\cite{qwen2024qwen25}. Qwen2.5-14B exceeds the 10-billion guideline but still runs on one GPU.  A frontier model costs more with every token, so a long sequence of calls becomes more expensive with each turn. A rented GPU costs the same per hour whether it is busy or idle, so its cost per task falls as more tasks share the same hour.

A state machine describes a procedure as a finite set of states connected by transitions, each of which may carry a guard, which is a Boolean test that decides whether it is taken. Suppose the set of states is fixed before execution begins and the machine keeps no variables of its own. Simple graph algorithms can then check a plan before it runs, for instance that every transition points at an existing state and that every state can reach one that ends the run. Industry has long written procedures in this form, in batch control recipes~\cite{isa88} and in the sequential function charts of programmable controllers~\cite{iec61131}. Section~\ref{sec:planlayer} describes our plan language in full, together with the benefits and costs of its restrictions.

%% file: p4/sections/03_plan_layer.tex
\section{The Plan Layer}
\label{sec:planlayer}

\begin{figure}[t]
  \centering
  \includegraphics[width=\linewidth]{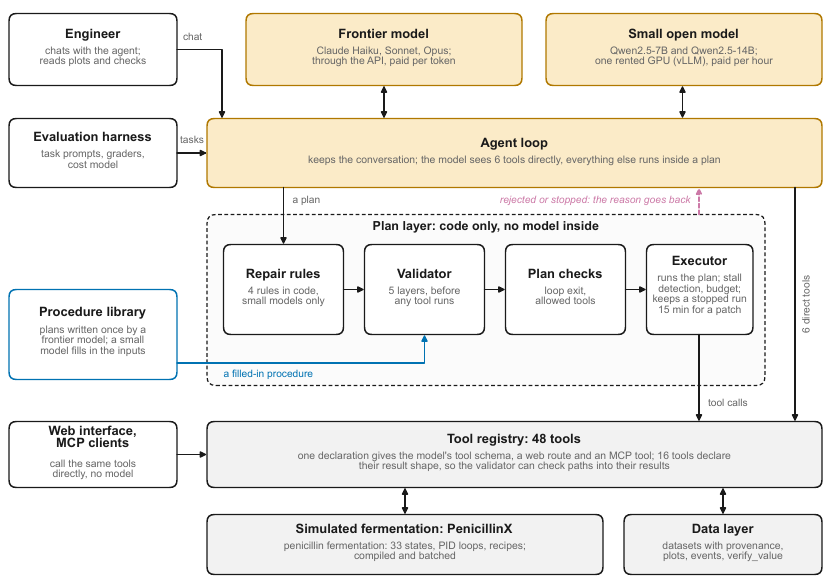}
  \caption{System overview. Models sit at the top and the simulator at the bottom. The plan layer in the middle contains no model. A plan that the validator rejects, or that the executor stops, returns to the model with the reason. The procedure library on the left holds plans written by a frontier model and is used only in the plan-delegation condition of Section~\ref{sec:delegation}.}
  \label{fig:architecture}
\end{figure}

Figure~\ref{fig:architecture} shows the system. With plans enabled, the agent loop holds the conversation and offers the model six tools directly; every other tool runs inside a plan. Between the loop and the tools sits the plan layer, which contains no model. It consists of four repair rules (Section~\ref{sec:repaircode}), the validator, two plan checks and the executor. Below it, a single registry declares 48 tools, shared by the agent, a web interface and clients of the Model Context Protocol~\cite{anthropic2024mcp}. Each declaration produces the model's tool schema, a web route and a protocol tool. Sixteen tools also declare the fields they return. Where that list is closed, the validator can check, before a plan runs, that every field the plan reads will exist. Elsewhere it can only warn.

\subsection{The Plan Language}
\label{sec:language}

Our examples come from the testbed of Section~\ref{sec:testbed}, a simulated industrial penicillin fermentation. Each fermentation run is a batch, identified by a session ID. An agent advances a batch through simulated time in steps of a few hours, reads its measurements, and adjusts its feeds and set points. Penicillin, the product, accumulates over the batch, and its concentration is the main measure of progress, so most of our tasks state their goals in terms of it.

\begin{figure}[t]
  \centering
  \begin{minipage}[c]{0.60\linewidth}
\begin{lstlisting}[style=json]
{ "initial": "advance", "max_steps": 20,
  "entry":   { "sid": "b3ea5498" },
  "states": {
    "advance": { "type": "tool", "tool": "advance_time",
                 "input": { "session_id": "$entry.sid",
                            "hours": 5 },
                 "transitions": [ { "to": "check" } ] },
    "check":   { "type": "tool", "tool": "observe_batch",
                 "input": { "session_id": "$entry.sid" },
                 "transitions": [
       { "when": "$last.observation.penicillin >= 5.0",
         "to": "done" },
       { "when": "$last.observation.done", "to": "done" },
       { "to": "advance" } ] },
    "done":    { "type": "tool", "tool": "get_batch_summary",
                 "input": { "session_id": "$entry.sid" },
                 "transitions": [] } } }
\end{lstlisting}
  \end{minipage}\hfill
  \begin{minipage}[c]{0.36\linewidth}
    \centering
    \includegraphics[width=\linewidth,trim=214 2 0 30,clip]{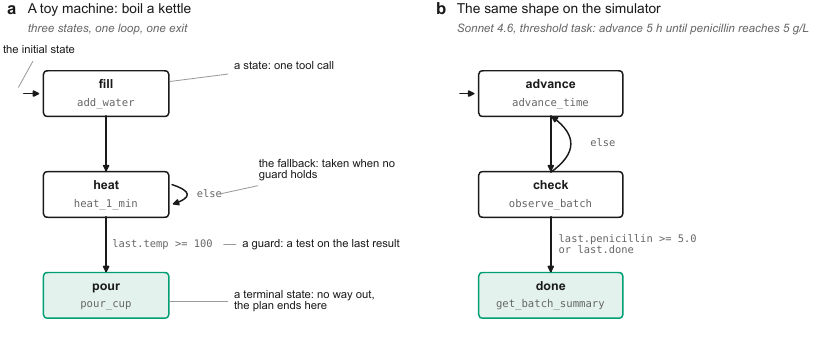}
  \end{minipage}
  \caption{A plan as sent and as drawn. Claude Sonnet 4.6 wrote this plan for the threshold task: advance the batch by 5~h until penicillin reaches \SI{5}{\gram\per\litre} or the batch ends, then report. Left: the \code{run\_machine} input, with the session identifier shortened. Right: its graph. The arrow without a guard is the fallback, and the shaded state is terminal. In this and every later drawing of a plan, guards are abbreviated: the \code{\$} prefix and intermediate fields such as \code{observation} are omitted.}
  \label{fig:plan}
\end{figure}

A plan is a JSON object passed to a single function call, \code{run\_machine}. Figure~\ref{fig:plan} shows a plan that Claude Sonnet 4.6 wrote for one of our tasks, together with its graph. The field \code{initial} names the first state, \code{max\_steps} is the step budget, the number of steps after which the executor halts the run, and \code{entry} holds the plan's inputs, here the session ID of the batch to act on. Each state is either a tool state, which calls one tool, or a replan state, which ends the run on purpose and returns control to the model with a message. The inputs of a tool state are literals or references to stored values, the latter denoted by a \$ symbol. The reference \code{\$entry.sid} reads an entry input, \code{\$last} is the result of the most recent step, and \code{\$check.observation} reads the latest result of the state named \code{check}. Transitions are tried in order, and the first whose guard holds is taken. Guards compare values with operators such as \code{==}, \code{<} and \code{>=}, combine comparisons with \code{and}, \code{or} and \code{not}, and may perform arithmetic on the values they read. A transition without a guard always fires and is placed last. A state without transitions is terminal, and the run ends when it is reached.

The language has no assignment. The executor stores the latest result of each state, but those results come from the tools, and the plan cannot set them. A plan has no variables, counters or other memory of its own. The language also has no state type for calling another plan. The validator does not yet reject a plan that calls one through a tool state, but no plan in our runs did so. Section~\ref{sec:finite} explains both exclusions.

Our state machines differ from the classical finite automaton in where their input comes from. A classical automaton consumes symbols from a tape. In our plans, entering a state calls a tool, and the machine reads the result of that call. A run is a sequence of tool calls, and its trace records each call and its result in order, as a batch record does. The model sends the whole graph in one reply, and the executor then runs it without the model.

The remaining design choices follow from one aim: a person should be able to read a plan, and a program should be able to check it, before anything runs. Each state calls exactly one tool, so the validator checks its inputs against one declaration, and the trace matches the drawing step by step. 
Inputs refer to values but do not compute them, because the tools compute and the plan only routes. Returning control to the model is itself a state. A reviewer can thus see every point at which the model re-enters, and a plan meant to run without the model can omit such states.

\subsection{Finite Control}
\label{sec:finite}

The central design decision was whether plans should have variables. Variables make plans far more expressive. Without them, plans remain simple enough to check exactly and at little cost. We chose the latter and explain the costs and benefits in this section.

\begin{figure}[t]
  \centering
  \includegraphics[width=\linewidth]{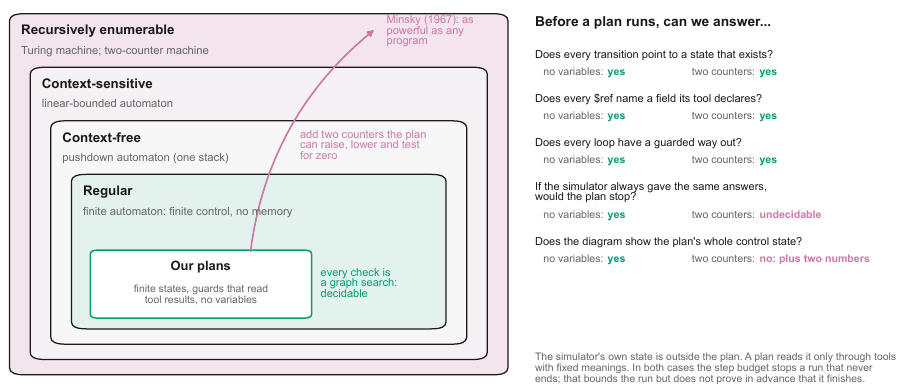}
  \caption{What finite control buys. Left: the Chomsky hierarchy, with our plans at the bottom. Adding two counters, each of which a plan could increment, decrement and test for zero, would lift plans to the top, because a two-counter machine can simulate any Turing machine~\cite{minsky1967computation}. Right: questions we would like to answer before a plan runs, for plans without variables and for plans with two counters. With counters, whether a plan stops becomes undecidable even if every tool always returned the same answer.}
  \label{fig:chomsky}
\end{figure}

Formal language theory orders machines by the memory they may use. Chomsky~\cite{chomsky1956three} showed that phrase-structure grammars are strictly more expressive than finite-state grammars. In the standard hierarchy of machines~\cite{hopcroft1979introduction}, finite automata have no memory beyond their current state and sit below pushdown automata, linear-bounded automata and Turing machines. Our plans sit at the bottom (Figure~\ref{fig:chomsky}). Strictly, a plan is a finite-state machine whose inputs are tool results, which are real numbers, so its input alphabet is infinite. For checking, however, what matters is the control, and the control is finite.

A single integer counter would make counting tasks easy to express. Minsky showed, however, that a machine with finite control and two counters, each of which it can increment, decrement and test for zero, can simulate any Turing machine~\cite{minsky1967computation}. With two counters, our plans would be as powerful as any program. By Rice's theorem, no general procedure can then decide any non-trivial property of what such a program does~\cite{rice1953classes}. In particular, whether a plan ever reaches a terminal state would become undecidable.

Without variables, termination can be decided in the following sense. Suppose each tool returned the same answer every time it was called. The next move then depends only on the current state and on which states have already run, since a guard may read their latest results. There are finitely many such configurations, and the set of states that have run can only grow. A plan with $|S|$ states therefore either ends or repeats a configuration, and so repeats forever, within $|S|^2$ steps. A program can decide which by simulating that many steps.

This guarantee concerns the language, not the process it controls. The simulator's answers change as the batch progresses, so a real run can loop until the batch ends, and finite control does not prove that a run ends. Three mechanisms bound runs in practice (Section~\ref{sec:execution}). The step budget caps every run, and stall detection stops a loop that makes no progress. The loop-exit check flags, before the run, a loop that advances time without testing for the end of the batch. What finite control does provide is that every structural question in Figure~\ref{fig:chomsky} has an exact and inexpensive answer, and that the drawn graph is the whole control state. A reviewer who reads the drawing has read everything that steers the run, whereas with counters the drawing would hide two numbers. The simulator, by contrast, keeps state of its own, such as the batch clock, which a plan reads through tools with fixed meanings (Section~\ref{sec:limitations}).

\begin{figure}[t]
  \centering
  \includegraphics[width=\linewidth]{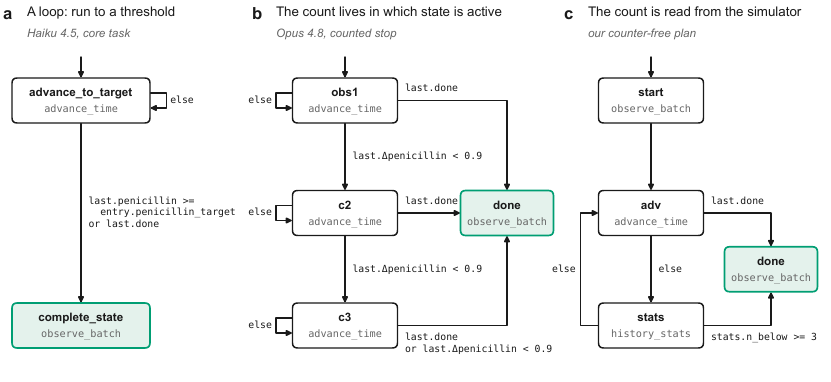}
  \caption{Three plans and where their memory lives. (a) Claude Haiku 4.5 runs a batch to a threshold, and counts slow states in its own summary by reading the history. (b) The count is held by which state is active: the second plan of Claude Opus 4.8 for the counted stop. (c) The count is read from the simulator: our counter-free plan, which asks a read-only tool how many slow steps have occurred.}
  \label{fig:counting}
\end{figure}

One of our limit scenarios requires a count, and its prompt does not warn the model that the language cannot hold one. We designed it to observe how models respond to the restriction. The model must advance a batch in fixed steps and count the steps in which penicillin rose by less than a set amount. The batch must stop as soon as three such steps have occurred. A language with a counter expresses this task in a few lines; ours cannot hold the count. We refer to this task as the counted stop, and Section~\ref{sec:frontierlimit} reports how Claude Opus 4.8 worked around the restriction.

The task can still be expressed within the language if the simulator keeps the aggregate. A counter is dangerous inside a plan because the plan can change it. A count that the simulator keeps and the plan only reads carries no such danger, and the plan retains finite control. We built such a tool, \code{history\_stats}. Given a batch, a start hour, a chunk length and a threshold, it returns the number of chunks in which penicillin rose by less than the threshold. It also returns the individual changes and their mean. 

With this tool, the counted stop becomes the four-state plan of Figure~\ref{fig:counting}c: observe, advance, read the count, and stop when \code{\$stats.n\_below >= 3}. We ran it through the unmodified validator and executor. The validator raised no errors and the plan checks raised no findings. The plan stopped the batch at the correct step, and the scenario's grader accepted it. In practice, we would expose a small set of such read-only aggregates, for instance a running mean or the last five measurements, each with a fixed meaning. We would not expose a general store that a plan could write to, because such a store would again be a counter.

\subsection{What Plans Can Express}
\label{sec:shapes}

\begin{figure}[t]
  \centering
  \includegraphics[width=\linewidth]{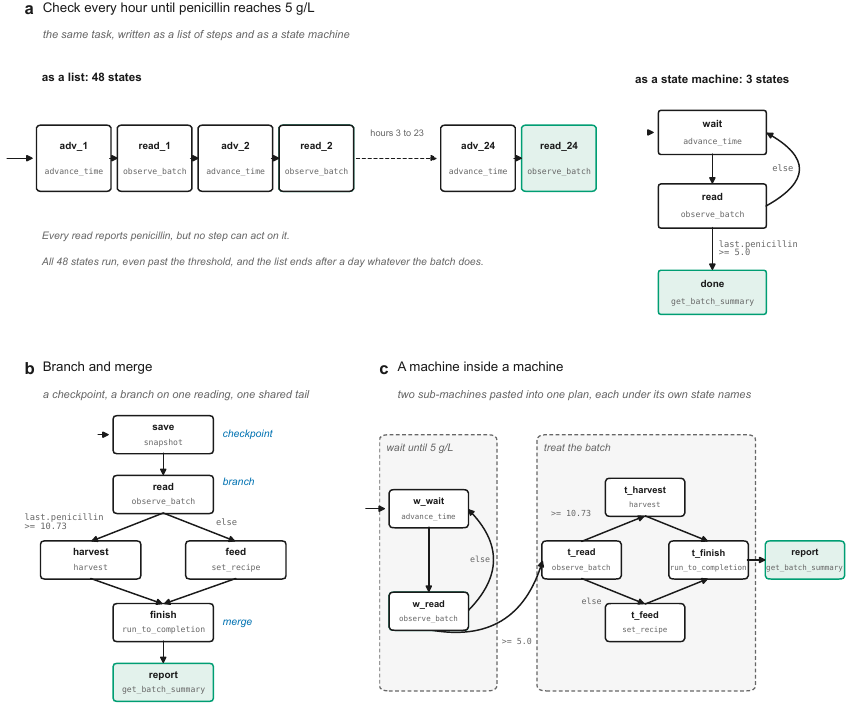}
  \caption{Three patterns in schematic form. These are illustrations rather than plans a model sent, but every state calls a real tool and every guard is valid plan syntax. (a) One task written two ways. As a list, checking every hour for a day takes 48 states, none of which can stop the run. As a state machine it takes three, and the guard on \code{read} ends the loop when the simulator reports the threshold. (b) A checkpoint, a branch on one reading, and a merge into one shared tail. (c) The loop of (a) and the branch of (b) as two sub-machines of one plan. The exit of the first leads into the entry of the second, and name prefixes keep the inlined states apart.}
  \label{fig:patterns}
\end{figure}

A linear plan is a list of steps fixed when it is written, and it falls short in two ways. Some conditions it cannot express at all. A rule such as ``harvest if penicillin has reached the target, feed if not'' needs the simulator's answer to select the next step, and a list has only one next step. Other tasks it can express only at length. Checking a batch every hour until penicillin reaches \SI{5}{\gram\per\litre} requires two states per hour, or 48 for one day (Figure~\ref{fig:patterns}a). Even then the list cannot stop at the threshold, because stopping is a condition, so it runs all 48 states regardless of the batch. A state machine expresses the same task as a loop of three states. The guard on the reading lets the process decide when to stop, and the plan remains three states for an hour or a week, with only its step budget changed.

A state with two or more guarded transitions is a branch: the plan reads the process, and the first guard that holds selects the path. A state that several paths enter is a merge, after which the paths are one again, so the steps they share are written once (Figure~\ref{fig:patterns}b). Branches nest, which turns a plan into a decision tree, and merges prevent the tree from copying its tail into every leaf. A snapshot taken immediately before a branch serves as a checkpoint. A later plan can restore it and take the other path, so a decision already made can still be tried both ways.

A part of a plan with one entry and known exits is a machine in its own right. The loop of Figure~\ref{fig:patterns}a, which waits until \SI{5}{\gram\per\litre}, is one such part, and the branch and merge of Figure~\ref{fig:patterns}b, which treats the batch, is another. Connecting the exit of the first to the entry of the second yields a larger plan (Figure~\ref{fig:patterns}c). A plan can thus grow without becoming harder to read. Each sub-machine can be written, read and tested as a plan of its own, and the enclosing plan needs to know only where it starts and how it can end.

Because the language has no state type for calling another machine, a sub-machine is inlined rather than called. Its states join the outer plan under their own names, and the result is one flat machine that the validator checks and the executor runs like any other. The plan Opus wrote for 32 batches has this form: one four-state branch and merge, repeated 32 times under new names (Section~\ref{sec:frontierscale}). Inlining is deliberate. A sub-machine that could call itself would need a stack to record where to return, and a stack is one level up the hierarchy of Section~\ref{sec:finite}. Inlined copies keep every plan finite. A whole plan can nevertheless serve as a subroutine one level up. Stored with its inputs as parameters, it can be run by name, as a program calls a function (Section~\ref{sec:delegation}).

\begin{figure}[!tbp]
  \centering
  \includegraphics[width=\linewidth]{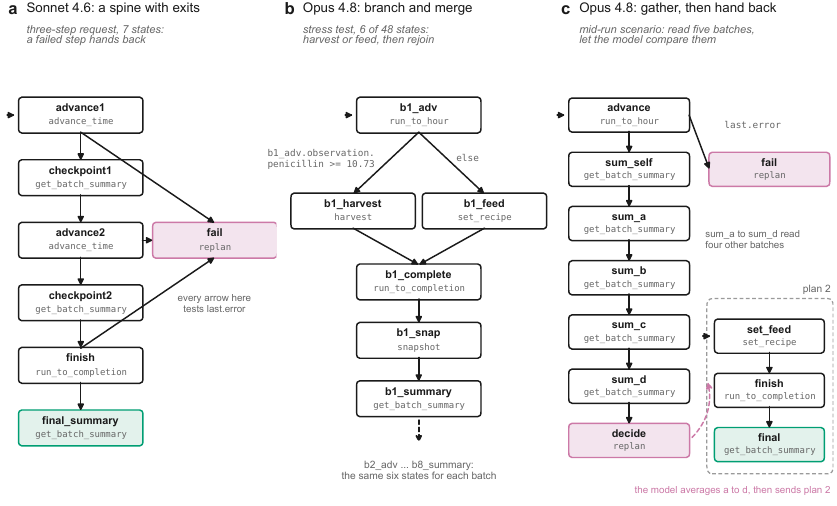}
  \caption{(a) Claude Sonnet 4.6 on the three-step core task: six steps in a line, with an exit to a replan state from each step that changes the batch. (b) Claude Opus 4.8 in the eight-batch stress test: the six states of batch 1, out of 48. The guard reads an earlier state by name. (c) Claude Opus 4.8 on the mid-run scenario: the first plan gathers five readings and returns control. After the model's decision, a second plan of three states runs. Green: terminal state. Pink: replan state.}
  \label{fig:shapes}
\end{figure}

The models wrote all of these structures. Figure~\ref{fig:shapes} shows a linear plan with exits, a branch and merge repeated across batches, and a plan that gathers readings before returning control. The most complex plans that ran to an end include a decision tree with four endings, a loop with three exits and a plan of 128 states for 32 batches, and Section~\ref{sec:frontierscale} shows and discusses them.

\subsection{Validation and Execution}
\label{sec:validation}

\begin{figure}[!tbp]
  \centering
  \includegraphics[width=\linewidth]{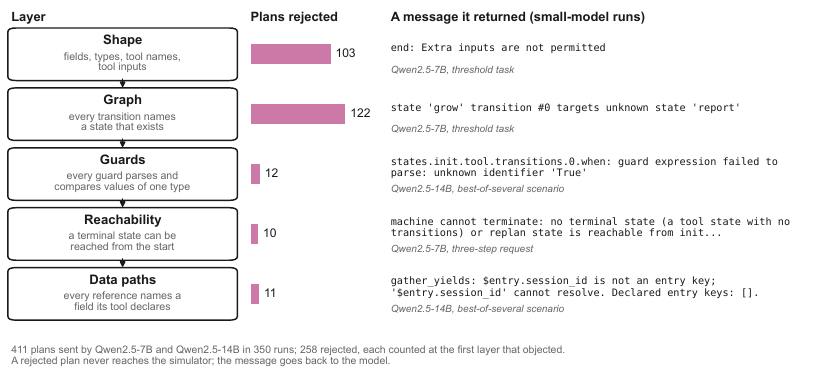}
  \caption{The five layers of the validator, with the number of small-model plans each layer rejected and one verbatim message per layer. The counts cover the 411 plans that Qwen2.5-7B and Qwen2.5-14B sent in 350 runs, re-validated as sent. Each of the 258 rejected plans is counted at the first layer that objected. Section~\ref{sec:repaircode} discusses the counts.}
  \label{fig:validator}
\end{figure}

Every plan passes through the validator before any tool runs. The validator checks five layers in order (Figure~\ref{fig:validator}). The shape layer checks fields, types, tool names and tool inputs. The graph layer checks that every transition names a state that exists. The guard layer checks that every guard parses and compares values of the same type. The reachability layer checks that a terminal state, or a replan state, can be reached from the initial state. The data-path layer checks every reference against the result shapes of the tools. Where a shape is closed, a reference to a field the tool does not return is an error. Where a tool declares no shape, or one that admits extra fields, the layer can only warn. If any layer objects, the plan never reaches the simulator. The model receives the error messages instead, each naming the state and the field concerned. The validator thus checks the form of a plan and not its meaning. A guard can pass every layer and still state the wrong rule. Testing the plan on unseen cases is the step that exposes this, as in the workflow of Section~\ref{sec:dts}.

\begin{figure}[!tbp]
  \centering
  \includegraphics[width=\linewidth]{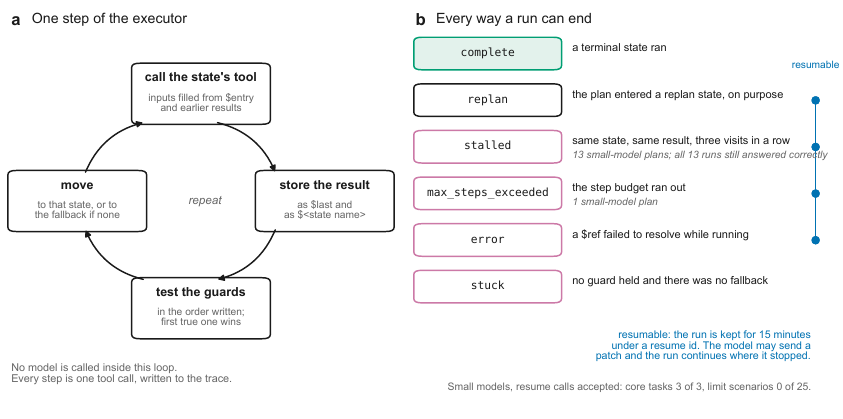}
  \caption{The executor. (a) One step of execution. (b) The six statuses with which a run can end. Four of them keep the run for 15 minutes under a resume identifier, so that the model can patch the plan and continue where the run stopped. Counts are from the small-model runs and are discussed in Section~\ref{sec:repairs}.}
  \label{fig:executor}
\end{figure}

\phantomsection\label{sec:execution}%
The executor is a short loop (Figure~\ref{fig:executor}a). It fills the inputs of the current state, calls the tool, and stores the result as \code{\$last} and under the name of the state. It then tests the guards in order and moves to the selected state. A tool that fails does not end the run. Its error is returned as a result that a guard can test, which is why many plans carry a guard on \code{\$last.error}.

A run ends with one of six statuses. A run is \code{complete} when a terminal state has run, and \code{replan} when the plan has entered a replan state on purpose. It is \code{stalled} when the same state has produced the same result on three consecutive visits, so that the loop makes no progress. It ends with \code{max\_steps\_exceeded} when the step budget is exhausted, and with \code{error} when a reference fails to resolve during the run or the plan fails validation. Finally, a run is \code{stuck} when no guard holds and the state has no fallback. Stall detection and the step budget act as run-time safeguards. Neither requires a model, and neither costs a model call by itself. Four statuses keep the run for 15 minutes under a resume identifier: \code{error}, \code{replan}, \code{stalled} and \code{max\_steps\_exceeded}. In this window the model may send a patch that replaces states or extends the budget. The executor re-validates the patched plan and continues without repeating the steps already taken, which matters when those steps have changed the batch. A model that re-sends the whole plan instead repeats those steps.

Two plan checks extend the validator. Both target errors that recurred in failed small-model plans. The loop-exit check flags a loop that advances time without ever testing whether the batch has ended. The allowed-tools check flags a tool that the procedure does not permit, such as one that starts a new batch. 

%% file: p4/sections/04_setup.tex
\section{Experimental Setup}
\label{sec:setup}

\subsection{Testbed: PenicillinX}
\label{sec:testbed}

IndPenSim simulates penicillin fermentation at industrial scale and was released as a benchmark for monitoring and control~\cite{goldrick2015development,goldrick2019modern}. The mould \emph{Penicillium chrysogenum} grows in a stirred tank of about 100,000~L, fed with sugar over a batch of about 230~h. Operators steer the batch through the sugar and precursor feeds, the aeration and agitation, and the set points of the temperature and pH control loops, and they decide when to harvest.

PenicillinX implements the IndPenSim process model, with 33 state variables, its control loops and its recipes, in JAX. We used the published MATLAB implementation as ground truth, and our simulator agrees with it to within 0.125\% on penicillin concentration. Its speed, however, makes it much more suitable for running experiments. A full 230~h batch takes about 2~s on one CPU, and 128 batches run together in 17.4~s. On a GPU, simulating 2,048 batches in parallel takes 12.3~s, or 6~ms per batch. The simulator can also snapshot the state of a reactor and branch from it, so that one batch can be continued under several alternative decisions. These capabilities allow a procedure to be tested on many scenarios in little time.

\begin{figure}[t]
  \centering
  \includegraphics[width=\linewidth]{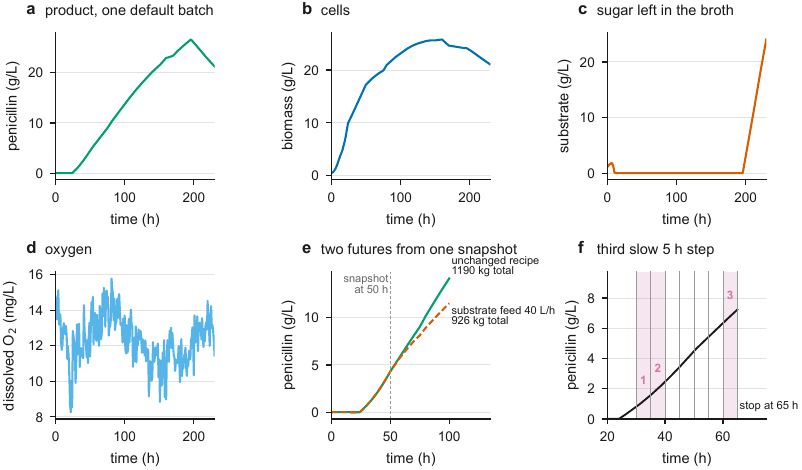}
  \caption{The simulated process. (a--d) One batch on the default recipe over 230~h. (e) A limit scenario: snapshot a batch at 50~h and run two copies to 100~h, one on the unchanged recipe and one with the substrate feed raised to \SI{40}{\litre\per\hour}. (f) Another limit scenario: advance in 5~h steps from 30~h and stop at the third step in which penicillin rose by less than \SI{0.9}{\gram\per\litre}. The shaded steps are the slow ones, and the third ends at 65~h. Panels (e) and (f) come from running the plans that Claude Opus 4.8 wrote for these two scenarios through our executor.}
  \label{fig:reactor}
\end{figure}

PenicillinX is open source and available at \url{https://github.com/omarbay/PenicillinX}.
Figure~\ref{fig:reactor} shows one simulated batch and two of the limit scenarios.

\subsection{Models, Conditions and Tasks}
\label{sec:conditions}

The frontier models are Claude Haiku 4.5, Claude Sonnet 4.6 and Claude Opus 4.8, called through the Anthropic API and costed at list prices (Section~\ref{sec:costmodel}). The small models are Qwen2.5-7B-Instruct and Qwen2.5-14B-Instruct, served with vLLM on one NVIDIA A40 rented at \$0.59 per hour.

Every model operates under up to three conditions. In stepwise operation, the model calls ten reading and acting tools directly and has no access to \code{run\_machine}. In the linear-plan condition, the model is instructed to write plans without guards, branches or loops. This was a prompting baseline. In the state-machine condition, the model has the full plan language. Apart from the paragraph that defines the condition and the tools offered directly, the system prompt and the tasks are the same in every condition.

Every state-machine result in this paper includes the repairs that were active in its runs. These are the validator's feedback and the executor's run-time safeguards for all models, and the four repair rules for the small models (Section~\ref{sec:repairs}). The plan checks were used as a gate in only one experiment (Section~\ref{sec:repairreprompt}). The state-machine results therefore carry the full cost of re-prompting.

The five core tasks are everyday operating requests. The agent must report a current value, compare two batches, or advance a batch until penicillin reaches a threshold or the batch ends. It must also run a batch to completion and carry out an ordered request in three steps. Each Claude model ran every task three times in each of the three conditions, for 135 runs in total. Qwen2.5-7B ran each task three times stepwise and five times with plans, and Qwen2.5-14B five times in both. The outcome of every run is graded against the state of the simulator.

Six monitoring tasks repeat one decision many times. Each starts from a batch in mid-run and asks the agent to advance it in steps of 5~h, to check named readings after every step, and to stop as soon as a stated condition holds. The tasks differ in the number of checks before the condition holds and in the kind of decision. The grader replays the rule on the same batch and compares the report with the replay. It also checks that the agent's own batch stopped at the right time, so a correct value read in passing does not count.

Five limit scenarios test what the plan language cannot express directly. One requires a harvest total at the right hour. One requires session identifiers to be carried through a snapshot and two restores. One requires a count (Section~\ref{sec:finite}). One requires the best of several batches whose number the prompt does not state, and one requires a mid-run decision based on an average over other batches. Claude Opus 4.8, Claude Sonnet 4.6 and Qwen2.5-14B attempted each scenario three times. We also read from the event log whether each run did what the task asked. Two further studies probe scale and meaning. In a stress test, Claude Opus 4.8 was asked to observe $N$ batches and harvest or re-feed each one, planning the whole job in advance. In a classification study, Claude Sonnet 4.6 wrote plans that sort operating points of a chemostat into three stability regimes, using tools that return steady states but never the regime.

\subsection{Metrics}
\label{sec:metrics}

For a set of $N$ runs with $S$ successes and total run time $T$ on a GPU rented at $r$ dollars per hour, we report the success rate and the cost per completed task,
\begin{equation}
\sigma = \frac{S}{N}, \qquad
c_{\mathrm{GPU}} = \frac{rT}{S}, \qquad
c_{\mathrm{API}} = \frac{1}{S}\sum_{i=1}^{N}\left(n^{\mathrm{in}}_i p^{\mathrm{in}} + n^{\mathrm{out}}_i p^{\mathrm{out}} + n^{\mathrm{cr}}_i p^{\mathrm{cr}} + n^{\mathrm{cw}}_i p^{\mathrm{cw}}\right),
\label{eq:metrics}
\end{equation}
where $c_{\mathrm{GPU}}$ applies to the small models and $c_{\mathrm{API}}$ to Claude. The API cost sums input, output, cache-read and cache-write tokens, each at its list price. $T$ counts only the time the runs took, not idle hours of the rental; Section~\ref{sec:cost} adds those. A run that overflowed the context window of the model counts as a failure. We also report $R$, the mean number of model calls per run (Section~\ref{sec:background}).

For each small model, we compare its plan configuration with its own stepwise condition through three quantities,
\begin{equation}
\rho_R = \frac{R_{\mathrm{plan}}}{R_{\mathrm{step}}}, \qquad
\rho_c = \frac{c_{\mathrm{plan}}}{c_{\mathrm{step}}}, \qquad
\Delta\sigma = \sigma_{\mathrm{plan}} - \sigma_{\mathrm{step}},
\label{eq:ratios}
\end{equation}
where a ratio below one favours plans. We also compare each small-model configuration with each Claude model $M \in \{\text{Haiku}, \text{Sonnet}, \text{Opus}\}$, once with Claude operating stepwise and once with Claude writing state-machine plans, $a \in \{\text{step}, \text{plan}\}$:
\begin{equation}
\kappa_{M,a} = \frac{c_{\mathrm{GPU}}}{c_{\mathrm{API},M,a}}, \qquad
\delta_{M,a} = \frac{\sigma}{\sigma_{M,a}} - 1.
\label{eq:vsclaude}
\end{equation}
A cost ratio $\kappa$ below one means that the small model was less expensive per completed task, and $\delta = -0.4$ means that it completed 40\% fewer tasks than that Claude condition.

On the monitoring tasks, a run whose condition holds after $k$ checks needs at least $k$ model calls in stepwise operation, one per decision, but a plan can make every decision without the model. For each condition we fit, by least squares over all its runs, the model calls $R$ and the run time $t$ as lines in $k$,
\begin{equation}
R(k) = \alpha_R + \beta_R\,k, \qquad
t(k) = \alpha_t + \beta_t\,k, \qquad
k^{*} = \frac{\alpha_{t,\mathrm{plan}} - \alpha_{t,\mathrm{step}}}{\beta_{t,\mathrm{step}} - \beta_{t,\mathrm{plan}}}.
\label{eq:crossover}
\end{equation}
The slope $\beta_R$ is the number of model calls that one further check costs. Writing a plan takes longer than one stepwise call, so plans start behind in time, and $k^{*}$ is the number of checks beyond which they are faster. We give $k^{*}$ with a 95\% bootstrap interval from 2,000 resamples drawn within each task and condition, and we compare success rates with Fisher's exact test.

%% file: p4/sections/06_frontier.tex
\section{Results}
\label{sec:results}

\subsection{Frontier Models}
\label{sec:frontier}

The Claude models rarely make mechanical errors in a plan, so they show what the plan layer offers when the model is capable. For them we measure what a plan changes in cost, time and reliability.

\subsubsection{Model Calls, Cost and Completion}
\label{sec:frontiercore}

Table~\ref{tab:claude} gives the results on the five core tasks. With state-machine plans, $R$ fell by 45\% for Haiku, 41\% for Sonnet and 39\% for Opus, to 2.00--2.13 model calls per task against 3.27--3.87 in stepwise operation. Input tokens per run fell by 24 to 43\%. Every plan-based run completed its task, 90 of 90, and 81 of them used the minimum of two model calls, one to write the plan and one to answer. The first plan passed the validator in 62 of the 64 plan-based runs that sent one, and in all 31 such runs in the state-machine condition.

\begin{table}[t]
  \centering\footnotesize
  \caption{With state-machine plans, every Claude model completed all 15 runs, at no more model calls than in the other conditions and at the lowest cost per completed task. Claude models on the five core tasks, 15 runs per cell. $R$ is the mean number of model calls per run. ``First plan valid'' counts runs that sent a plan. Cost is the API cost of the cell at list price.}
  \label{tab:claude}
  \begin{tabular}{@{}llccccc@{}}
    \toprule
    Model & Condition & Completed & $R$ & First plan valid & Cost (\$) & \$ per completed task \\
    \midrule
    Haiku 4.5  & stepwise      & 14/15 & 3.87 & --    & 0.169 & 0.0121 \\
               & linear plan   & 15/15 & 2.13 & 10/11 & 0.145 & 0.0097 \\
               & state machine & 15/15 & 2.13 & 10/10 & 0.122 & 0.0082 \\
    \midrule
    Sonnet 4.6 & stepwise      & 15/15 & 3.40 & --    & 0.456 & 0.0304 \\
               & linear plan   & 15/15 & 2.07 & 11/12 & 0.423 & 0.0282 \\
               & state machine & 15/15 & 2.00 & 12/12 & 0.410 & 0.0273 \\
    \midrule
    Opus 4.8   & stepwise      & 15/15 & 3.27 & --    & 0.777 & 0.0518 \\
               & linear plan   & 15/15 & 2.27 & 10/10 & 0.855 & 0.0570 \\
               & state machine & 15/15 & 2.00 & 9/9   & 0.699 & 0.0466 \\
    \bottomrule
  \end{tabular}
\end{table}

The state-machine condition was the least expensive per completed task for every model, 1.48 times less expensive than stepwise operation for Haiku and 1.11 times for Sonnet and Opus. The saving in cost is smaller than the saving in model calls. A plan is a long reply, and output tokens cost five times as much as input tokens, so part of what a plan saves in re-reading it spends in writing. For Opus, the linear-plan condition cost more than stepwise operation, \$0.0570 against \$0.0518 per completed task. Time followed the number of model calls. Opus, whose three conditions ran in one session, took 9.5~s per task on average with state-machine plans against 12.0~s in stepwise operation.

Pooled over the three models, two tasks account for almost all of the saving. The threshold task took 7.0 model calls in stepwise operation, one per check, and 2.22 with state-machine plans. The ordered three-step request took 4.11 against 2.00. Reading one value, comparing two batches and running a batch to completion took about two model calls in every condition, because there was nothing to save. The linear-plan condition shows how strongly the threshold task calls for a loop: instructed to write plans without loops, the models wrote one anyway in 7 of the 9 runs.

\subsubsection{Beyond the Core Tasks}
\label{sec:frontierscale}
\begin{figure}[t]
  \centering
  \includegraphics[width=\linewidth]{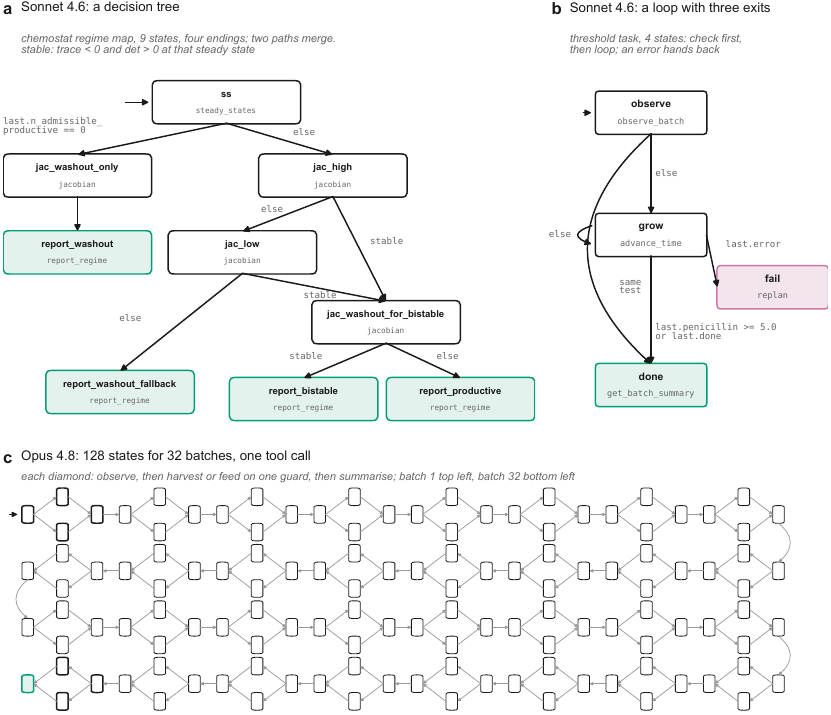}
  \caption{The most complex plans that ran to an end, redrawn from \code{run\_machine} calls. (a) Sonnet 4.6 on the chemostat regime map: nine states and four endings, correct on all 500 held-out points. \emph{stable} abbreviates a guard that the Jacobian has a negative trace and a positive determinant; at \code{jac\_high} and \code{jac\_low} the guard also tests that the steady state exists. (b) Sonnet 4.6 on the threshold task: one loop and three exits, two of which test the same guard. (c) Opus 4.8 on 32 batches: all 128 states, in rows of eight batches in the order they run. The validator rejected its first version, whose 32 guards read \code{\$last.penicillin}.}
  \label{fig:complex}
\end{figure}

Plan size did not limit Opus. In six stress-test runs with 8 to 96 batches, it treated 247 of 248 batches correctly. Up to $N = 32$ it wrote a single plan, the largest with 128 states (Figure~\ref{fig:complex}c), and from $N = 64$ it split the job into several plans, against the request. Three of its six first plans read \code{\$last.penicillin} instead of \code{\$last.observation.penicillin}, at $N = 32$ in all 32 guards. The validator rejected each before it ran, and the model fixed the paths in its next plan.

A valid plan is not necessarily a correct one. Of the twelve first plans with which Sonnet 4.6 sorted chemostat operating points into three stability regimes, seven were correct on all 500 held-out points (Figure~\ref{fig:complex}a). The other five passed every validator check yet encoded the wrong rule. Running the plans on held-out points exposed all five, and shown its errors on the points it could see, the model corrected three. The workflow of Section~\ref{sec:dts} therefore tests every procedure on inputs its author has never seen.

\phantomsection\label{sec:frontierlimit}%
On the limit scenarios, even Opus had to move decisions out of the plan. It was graded correct on all 15 runs, at 2.93 model calls, 44~s at the median and \$0.0895 per run. These runs are the reference for the small model in Section~\ref{sec:shortfalls}, and their plans are the ones it executes in Section~\ref{sec:delegation}. Where the language sufficed, the plans stayed as small. Where it did not, Opus decided in its own replies: between two plans on the mid-run scenario (Figure~\ref{fig:shapes}c), and after the plan on the best-of-several scenario. Read-only aggregates kept by the simulator would move such decisions back into the plan (Section~\ref{sec:finite}).

The counted stop shows the cost of finite control most directly. The task starts at 30~h, advances in 5~h steps and should stop at the third step in which penicillin rose by less than \SI{0.9}{\gram\per\litre}, which happens at 65~h. Opus found a different workaround in each of its three runs, and none of its plans stopped the batch at 65~h. In the first, a plan returned control at the first slow step so that the model could keep the count. Its next plan held the count in its active state (Figure~\ref{fig:counting}b) but started from zero, although one slow step had passed, and stopped at 70~h. Started at 30~h, the same plan stops at 65~h (Figure~\ref{fig:reactor}f). In the other two runs, its plans ran the batch to 90~h and to 230~h, and the model counted the slow steps in its reply. All three runs were graded correct, because the grader checks only the answer. In a plant, a batch run past its stop cannot be undone by a correct report (Section~\ref{sec:limitations}), so Table~\ref{tab:delegation} does not count these runs as completed. The counter-free plan of Figure~\ref{fig:counting}c, by contrast, stopped after 16 steps at 65.0~h with penicillin at \SI{7.232}{\gram\per\litre}, the true values.

%% file: p4/sections/05_repairs.tex
\FloatBarrier
\subsection{Repairs}
\label{sec:repairs}

A plan from a frontier model usually passes the validator at the first attempt, whereas a plan from a small model usually does not. Between the model and the simulator we built and tested seven repairs. For each, we report how often the failure occurred, what the repair costs, how well it worked, and why the failure occurs. Unless stated otherwise, the numbers in this subsection come from the two Qwen models.

\begin{figure}[!tbp]
  \centering
  \includegraphics[width=\linewidth]{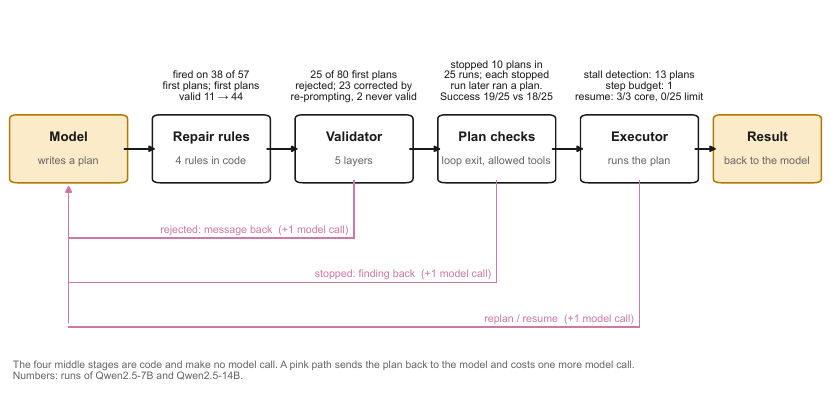}
  \caption{Where repairs happen. A plan passes four stages of code on its way to the simulator, and none of them calls a model. Each pink path returns the plan to the model and costs one further model call. Numbers are from runs of Qwen2.5-7B and Qwen2.5-14B.}
  \label{fig:pipeline}
\end{figure}

\phantomsection\label{sec:repaircost}%
A plan can fail at four points (Figure~\ref{fig:pipeline}). It can be malformed as written, it can fail a layer of the validator, it can be valid but wrong in meaning, or it can go wrong while it runs. Repairs differ in who performs them. The repair rules, stall detection and the step budget are performed by code alone, need no model, and cost no model call. For the validator and the plan checks, code finds the fault and returns a message, and the model must send a revised plan. Replan and resume leave both the finding and the correction to the model.

\begin{figure}[!tbp]
  \centering
  \includegraphics[width=\linewidth]{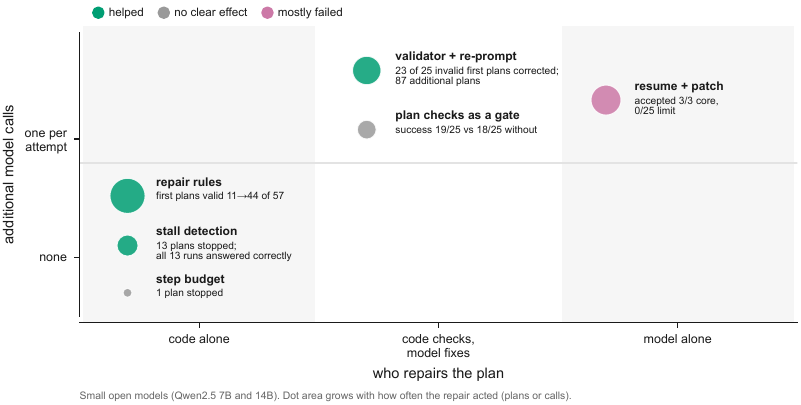}
  \caption{Every repair on two axes: who performs it, and how many additional model calls it costs. Colour indicates whether it helped, and the area of each dot grows with the number of plans or calls the repair acted on. Small models only.}
  \label{fig:repairmap}
\end{figure}

The unit of repair cost is the model call. A repair performed in code costs none, and a repair the model must make costs one model call per attempt. If a failure occurs with probability $p$ and takes on average $a$ attempts to correct, the expected additional cost per run is
\begin{equation}
\Delta R = p\,a \ \text{model calls}, \qquad \Delta C = \Delta R \cdot c_{\mathrm{call}},
\label{eq:repaircost}
\end{equation}
where $c_{\mathrm{call}}$ is the price of one model call. Figure~\ref{fig:repairmap} places every repair on these two axes.

\subsubsection{Repairs Made in Code}
\label{sec:repaircode}

To measure how often each layer of the validator fires, we re-validated every plan the two Qwen models sent, in the form they sent it and as recorded in the run transcripts: 411 plans in 350 runs. The validator rejected 258 of them (Figure~\ref{fig:validator}). The graph layer rejected 122 and the shape layer 103. The remaining three layers rejected 33 between them, 12 at the guard layer, 10 at reachability and 11 at the data-path layer. Most rejections are mechanical, such as a transition to a state the plan never defines or a field the schema does not allow. 

Reading every rejected small-model plan, we found the same few slips recurring. A plan arrived without the \code{machine} field that encloses it. A state sat beside the \code{states} object instead of inside it, because the model had closed the object too early. A state named a tool but omitted its type. Most often, a transition pointed at a state, typically named \code{report} or \code{complete}, that the plan never defined. Most of these slips do not require the model's judgement to correct, so four rules repair them before the validator runs. Their purpose is only to fit the plan to the schema, so that it can run and reach an end. The first three reshape the plan, and the fourth adds a missing end state when its name reads as an ending, such as report or done. Any other missing state goes back to the model. The validator itself is unchanged and still decides whether a plan is accepted.

Across the experiments that used them, the rules made 39 repairs in 38 of 57 first plans, 33 times to add a missing ending and 6 times to move a stray state. They raised the number of valid first plans from 11 to 44 of 57. Listing~\ref{lst:ending} shows the most common case. The effect depends on the model. For Qwen2.5-7B, the rules raised valid first plans from 4 to 10 of the 13 runs that planned, and they reduced $R$ from 4.40 to 2.84. For Qwen2.5-14B on the monitoring tasks, they raised them from none to 25 of 29 (Section~\ref{sec:loops}). On the core tasks, where Qwen2.5-14B already completed 24 of 25 runs without them, the rules made no measurable difference to completion, model calls or cost.

\begin{lstlisting}[style=json,float=t,caption={A repair made in code by the ending rule (Qwen2.5-14B, core task). The model was asked to run a batch to completion and sent a one-state plan whose loop exits to a state \code{report} that does not exist. The rule added that state as a read-only summary (lines marked +). The plan ran to \code{complete}, the task succeeded, and the repair cost no model call. Session identifiers are shortened.},label=lst:ending]
"advance": { "tool": "run_to_completion", "input": { "session_id": "a9904493" },
             "transitions": [ { "when": "$last.done", "to": "report" },
                              { "to": "advance" } ] }
+ "report": { "type": "tool", "tool": "get_batch_summary",
+             "input": { "session_id": "a9904493" }, "transitions": [] }
\end{lstlisting}

Stall detection stops a run when the same state returns the same result three times in a row. It fired on 13 small-model plans, and in all 13 runs the model went on to answer correctly, reading the answer from the trace. All 13 occurred on the threshold task, and nearly all were loops that never tested for the end of the batch. In that task the batch lasts 40~h and the threshold lies beyond its end, so the correct answer is the state at the end of the batch. The batch ended, the loop continued to call a finished simulator, and stall detection ended the loop. The loop-exit check of Section~\ref{sec:execution} now flags such loops before they run. Replayed on 74 earlier plans of the two Qwen models, it flagged all 11 that stall detection had stopped. It also flagged all 5 such plans among 27 collected after the check had been frozen. In one case, the model chose a step budget that was insufficient to complete the plan.

\subsubsection{Repairs Made by the Model}
\label{sec:repairreprompt}

When the validator rejects a plan, the model receives the errors and sends a new plan. This re-prompting is the default behaviour of the plan layer, and it costs one model call per attempt. Across six experiments, the models corrected 23 of the 25 invalid first plans in this way.

Re-prompting succeeds when the model can read the message and act on it. Table~\ref{tab:story} follows one run in which it took four attempts. The validator rejected a guard that read a field called \code{penicillin\_g\_per\_L} from the observation tool, which names the field \code{penicillin}. Another of our tools, \code{get\_batch\_summary}, does use the longer name, and the model carried it over. Part of the fault is ours, because two of our tools name the same quantity differently. The run succeeded, at six model calls against a typical two.

\begin{table}[t]
  \centering\footnotesize
  \caption{One re-prompting sequence, round by round (Qwen2.5-14B with the repair rules, threshold task). Each round is one model call.}
  \label{tab:story}
  \begin{tabularx}{\linewidth}{@{}c>{\raggedright\arraybackslash}p{1.4cm}X@{}}
    \toprule
    Round & Result & What happened \\
    \midrule
    1 & \code{error} & Sent with two states outside \code{states} and a missing \code{report}. The rules repaired both at no cost. The validator then rejected the guard \code{\$last.observation.penicillin\_g\_per\_L}: ``field `penicillin\_g\_per\_L' is not declared on the result shape (ObservationOut)''. \\
    2 & \code{error} & The model treated the field as a typing error and tried \code{pen\_g\_per\_L}, which was rejected in the same way. \\
    3 & \code{error} & The model returned to \code{penicillin\_g\_per\_L}, which was rejected again. \\
    4 & \code{error} & The model used the correct name, \code{penicillin}. The plan ran one reading and then stopped on \code{\$bootstrap.session\_id}, a field the summary tool does not return. \\
    5 & \code{complete} & With correct session identifiers throughout, the plan ran to its end. \\
    6 & answer & Correct: the batch ended at 40~h below the threshold. \\
    \bottomrule
  \end{tabularx}
\end{table}

The plan checks can also act as a gate that returns their findings to the model before the plan runs. In 25 runs of Qwen2.5-7B with the repair rules, the gate stopped 10 plans, and all 10 were corrected and their tasks completed. Overall task success barely changed, because stall detection already stops a loop without an end test at run time. The gate catches it before the run, where it costs a model call but no steps on the batch.

Resume was the least successful repair. Qwen2.5-14B sent three resume calls on the core tasks, all accepted, and 25 on the limit scenarios, none accepted, mostly because they named a run that did not exist.

\subsubsection{Summary}
\label{sec:repairsummary}

The inexpensive repairs are the deterministic ones: the repair rules and the two run-time safeguards cost no model calls. The repairs that rely on the model cost one model call per attempt, and they succeed only within the capability of the model. The validator's message sufficed for both Qwen models on the core tasks, whereas resume failed on every limit scenario. A design rule for small models follows. Every repair that requires no judgement should be made in code, and the model's attempts should be reserved for the faults that do. For a frontier model most of this machinery stays idle (Section~\ref{sec:frontier}).

%% file: p4/sections/07_small.tex
\FloatBarrier
\subsection{Small Models}
\label{sec:small}

We treat everything between the request and the answer as one system: the model, the repair rules, the validator and the executor. The system takes a task and returns an answer, and we measure its success, its model calls, its time and its cost on our hardware. We then ask what each small model gains and loses from the plan layer, and whether a small model can execute plans that a frontier model wrote.

\subsubsection{Core Tasks}
\label{sec:smallcore}

\begin{table}[t]
  \centering\footnotesize
  \setlength{\tabcolsep}{2.3pt}
  \caption{With state-machine plans, Qwen2.5-14B completed all 25 core tasks, whereas Qwen2.5-7B completed fewer than in stepwise operation. The whole system around each small model on the five core tasks. $R$: mean model calls per run. Wall: median seconds per run. $c_{\mathrm{GPU}}$: run time at the hourly rate, per completed task, one task at a time and without start-up or idle time (Section~\ref{sec:cost} adds both). $\rho_R$, $\rho_c$: against the same model's stepwise condition (Equation~\ref{eq:ratios}). The right-hand columns compare each configuration with Claude Haiku 4.5 (H), Sonnet 4.6 (S) and Opus 4.8 (O), first with Claude operating stepwise and then with Claude writing state-machine plans (Equation~\ref{eq:vsclaude}). A cost ratio $\kappa$ below 1 means less expensive per completed task than that Claude model. $\delta$ gives the tasks completed relative to that Claude model, in percent. Two 7B runs with plans overflowed their context and are counted at recovered calls and time.}
  \label{tab:small}
  \begin{tabular}{@{}llcccccc l ccc ccc@{}}
    \toprule
    & & & & & & & & & \multicolumn{3}{c}{$\kappa$} & \multicolumn{3}{c}{$\delta$ (\%)} \\
    \cmidrule(lr){10-12}\cmidrule(l){13-15}
    Model & Condition & Completed & $R$ & Wall (s) & $c_{\mathrm{GPU}}$ (\$) & $\rho_R$ & $\rho_c$ & Claude & H & S & O & H & S & O \\
    \midrule
    Qwen2.5-7B  & stepwise      & 13/15 & 2.67 & 16 & 0.0035 & 1    & 1    & stepwise & 0.29 & 0.12 & 0.07 & $-7$  & $-13$ & $-13$ \\
                &               &       &      &    &        &      &      & plans    & 0.43 & 0.13 & 0.08 & $-13$ & $-13$ & $-13$ \\
                & state machine & 18/25  & 2.84 & 20 & 0.0108 & 1.06 & 3.1  & stepwise & 0.89 & 0.36 & 0.21 & $-23$ & $-28$ & $-28$ \\
                &               &       &      &    &        &      &      & plans    & 1.32 & 0.40 & 0.23 & $-28$ & $-28$ & $-28$ \\
    \midrule
    Qwen2.5-14B & stepwise      & 24/25 & 3.60 & 27 & 0.0073 & 1    & 1    & stepwise & 0.60 & 0.24 & 0.14 & $+3$  & $-4$  & $-4$ \\
                &               &       &      &    &        &      &      & plans    & 0.89 & 0.27 & 0.16 & $-4$  & $-4$  & $-4$ \\
                & state machine & 25/25 & 2.88 & 35 & 0.0088 & 0.80 & 1.20 & stepwise & 0.73 & 0.29 & 0.17 & $+7$  & 0     & 0 \\
                &               &       &      &    &        &      &      & plans    & 1.07 & 0.32 & 0.19 & 0     & 0     & 0 \\
    \bottomrule
  \end{tabular}
\end{table}

Table~\ref{tab:small} gives the results. Qwen2.5-14B with state-machine plans completed all 25 core tasks, the only small-model configuration to do so, and every run that planned reached a valid plan. Against Claude in stepwise operation, it completed all 25 where Haiku missed one of 15, and matched Sonnet and Opus. It did so at 0.73 times the cost per completed task of Haiku, 0.29 times that of Sonnet and 0.17 times that of Opus. Plans also reduced the cost of Claude, so against Claude with plans the gap narrows. The 14B model then matched the completion of all three models at 1.07 times the cost of Haiku, about a third of that of Sonnet and a fifth of that of Opus.

Against its own stepwise operation, the 14B model used a fifth fewer model calls with plans ($\rho_R = 0.80$). It paid a fifth more per completed task ($\rho_c = 1.20$), however, and its median run took 35~s against 27~s. A plan is a long reply, and a small model generates slowly. On our GPU, generating replies accounts for 35.2~s of the mean task time of 53.4~s (Section~\ref{sec:cost}). On the threshold task, the only core task that loops over tool results, plans reduced $R$ from 10.0 to 3.8. They also reduced the median run from 104~s to 47~s and the cost per completed task from \$0.0244 to \$0.0095. Success rose from 4 of 5 to 5 of 5. This was the one task that the 14B model missed in stepwise operation. On the other tasks the plan had little to save, because the 14B model was already efficient in stepwise operation. On the three-step request it placed every tool call in a single reply in all five stepwise runs, two model calls in all, whereas plans with the repairs took 4.2.

Qwen2.5-7B did well in stepwise operation, completing 13 of 15 tasks at 2.67 model calls and \$0.0035 per completed task, the least expensive cell in the study. With plans it completed 18 of 25, which is 23 to 28\% fewer tasks than Claude. Its model calls barely changed ($\rho_R = 1.06$), yet its cost per completed task tripled ($\rho_c = 3.1$). Failed runs still consume GPU time, and fewer successes share the bill. Three of its seven failures had one cause: on the task that runs a batch to completion, three of the five runs started a new batch, copying the worked example in our prompt. Two runs kept reading a session identifier from a result that does not hold one, one kept calling a tool that does not exist, and the seventh failure, a misread comparison, involved no plan. The threshold task was again the exception. With plans, every run of the 7B model took two model calls against 4.33 in stepwise operation, at \$0.0032 per completed task against \$0.0046.

Plans moved the costs of the two kinds of model in opposite directions. Relative to Haiku, the 7B model with plans cost 0.89 times as much per completed task when Haiku operated stepwise, and 1.32 times as much when Haiku also planned. Plans reduced the cost of Claude, which is billed per token, and raised the cost of the 7B small model, which is billed per second of GPU time, mostly because it retried way more.

For the 14B model, the plan layer therefore achieved full completion at a cost below that of every Claude model operating stepwise, and at about the cost of Haiku when Claude also plans. It cost more GPU time than the model's own stepwise operation, except on work that loops. For the 7B model, plans did not pay off. The least expensive operator in the study completed fewer tasks at a higher cost. Both models ran under the same system, so the difference points to model capability. In five of the six failed runs with plans, the plan was valid and ran, so the obstacle was what the plan said and not the syntax of the language. The plan layer can check a plan, repair its form and return it to the model, but it cannot supply competence the model lacks.

One gain does not appear in Table~\ref{tab:small}. In stepwise operation, each call is a fresh decision that no one can review in advance. When the 14B model placed every call of the three-step request in one reply, it wrote what amounts to a plan, but no validator or reviewer read it before it ran. With the plan layer, the same work arrives as a graph that the validator has read and a reviewer can read too. This property matters most in a plant (Section~\ref{sec:dts}).

\subsubsection{Monitoring Tasks}
\label{sec:loops}

On the core tasks, stepwise operation served the 14B model almost as well as plans. Its one miss came on the threshold task, the only core task in which the same decision recurs. The six monitoring tasks of Section~\ref{sec:conditions} repeat that decision between 4 and 20 times, and they vary its difficulty. We chose them to test where plans were expected to help, in tasks that rely on repeated decisions.

Three stop when penicillin reaches a threshold, after 4, 10 and 20 checks. One stops when dissolved oxygen falls below \SI{10.0}{\milli\gram\per\litre}, after 12 checks. At the fourth check, dissolved oxygen is only \SI{0.88}{\milli\gram\per\litre} above that threshold, and it stays above it until the twelfth. One stops when either of two conditions holds, and the condition the prompt names second holds first, after 10 checks. The last stops after 6 checks and then holds a changed control setting for a further 20~h. The agent reports the batch time and the readings at the stop. We wrote down the tasks, the grader, the analysis, the hypotheses and the rules for counting runs before the first run, and we recorded a hash of each file so that none could change afterwards. Before the run, a scripted check confirmed that the correct procedure passes each task by either route. It also confirmed that stopping one step early or late, attending to only one of two conditions, or omitting or mistiming the action fails.

\begin{table}[t]
  \centering\footnotesize
  \setlength{\tabcolsep}{3.2pt}
  \caption{Plans raised completion from 16 to 28 of 30, and the gap lies in the falling-reading, either-of-two and stop-then-act tasks. Qwen2.5-14B on the six monitoring tasks, five runs per task and condition. $k$: checks until the stop condition holds. $R$: mean model calls per run. Wall: median seconds per run. $c_{\mathrm{GPU}}$: run time at \$0.59 per hour, per completed task (Equation~\ref{eq:metrics}); no stepwise run of the falling-reading task succeeded. Every run is counted at its measured calls and time, except the plan run on the long threshold task that overflowed its context. Its 640~s and 19 calls were recovered from timestamps and the event log.}
  \label{tab:loops}
  \begin{tabular}{@{}lc cc cc cc cc@{}}
    \toprule
    & & \multicolumn{2}{c}{Completed} & \multicolumn{2}{c}{$R$} & \multicolumn{2}{c}{Wall (s)} & \multicolumn{2}{c}{$c_{\mathrm{GPU}}$ (\$)} \\
    \cmidrule(lr){3-4}\cmidrule(lr){5-6}\cmidrule(lr){7-8}\cmidrule(l){9-10}
    Task & $k$ & step & plan & step & plan & step & plan & step & plan \\
    \midrule
    Threshold, short   & 4  & 4/5 & 5/5 & 6.0  & 2.6 & 79  & 37 & 0.0152 & 0.0069 \\
    Threshold, medium  & 10 & 5/5 & 5/5 & 12.6 & 2.0 & 171 & 39 & 0.0282 & 0.0055 \\
    Threshold, long    & 20 & 4/5 & 4/5 & 22.4 & 5.6 & 310 & 42 & 0.0723 & 0.0323 \\
    Falling reading    & 12 & 0/5 & 5/5 & 7.6  & 2.0 & 70  & 19 & --     & 0.0035 \\
    Either of two      & 10 & 1/5 & 5/5 & 8.6  & 2.2 & 102 & 32 & 0.0862 & 0.0053 \\
    Stop, then act     & 6  & 2/5 & 4/5 & 7.8  & 2.8 & 106 & 46 & 0.0394 & 0.0125 \\
    \midrule
    All                &    & 16/30 & 28/30 & 10.83 & 2.87 & 104 & 36 & 0.0444 & 0.0102 \\
    \bottomrule
  \end{tabular}
\end{table}

\begin{figure}[t]
  \centering
  \includegraphics[width=\linewidth]{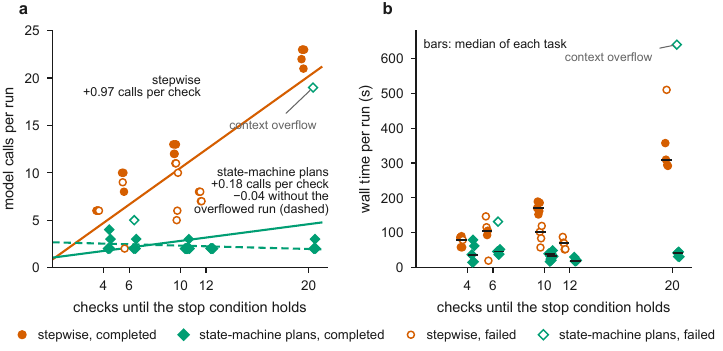}
  \caption{Each further check costs stepwise operation about one model call, while the plan line stays nearly flat. Model calls and run time of Qwen2.5-14B on the monitoring tasks, against the number of checks $k$ before the stop condition holds. Each point is one run; filled points completed the task. (a) Model calls, with least-squares lines over all runs of each condition (Equation~\ref{eq:crossover}). The stepwise line rises by 0.97 calls per check. The plan line is already nearly flat at $+0.18$, and even that small rise comes from one outlier, a run that spent its time trying to rewrite a reference, overflowing its context. Without that run, the plan line falls to $-0.04$ (dashed). With it, a further check still costs plans less than a fifth of what it costs stepwise operation. (b) Run time, with the median of each task and condition. Two tasks have $k = 10$ and are drawn side by side.}
  \label{fig:loops}
\end{figure}

With plans, the 14B model completed 28 of 30 runs; in stepwise operation it completed 16 (Table~\ref{tab:loops}; Fisher's exact test, $p = 0.0009$). The exact (Clopper-Pearson) 95\% intervals of the two rates, 0.78 to 0.99 and 0.34 to 0.72, do not overlap. Each further check cost the stepwise model 0.97 model calls, close to the one decision per check that the task demands (Figure~\ref{fig:loops}a). Plans held $R$ at 2.8 or below on five of the six tasks. On the sixth, one run that overflowed its context raised the mean to 5.6, above the 4 we had predicted. Plans were also faster. On every task, the median plan run took less time than the median stepwise run, from 37 against 79~s at four checks to 42 against 310~s at twenty (Figure~\ref{fig:loops}b). A plan run cost \$0.0102 of GPU time per completed task, against \$0.0444 for a stepwise run.

The largest gains came where the decision was close or compound: the falling reading with its near misses, the two competing conditions and the action after the stop. On these three tasks, plans completed 14 of 15 runs and stepwise operation 3 of 15. In 12 of the 14 failed stepwise runs, the model stopped or acted at a reading that did not meet its condition. It reported dissolved oxygen at \SI{10.88}{\milli\gram\per\litre}, for example, as below \SI{10.0}{\milli\gram\per\litre}. The other two failed for unrelated reasons: a miscopied session identifier and control settings that the task did not ask for. Stepwise, every check is a fresh judgement written in the model's reply. A plan states the condition once, as a guard, and the executor evaluates it at every step (Section~\ref{sec:execution}). No plan run failed on a comparison. Both failed runs used a faulty reference to the session identifier, which a further repair rule could correct in code.

On the three tasks that stop at a penicillin threshold, the gain was small, 14 against 13 of 15. Here the decision is a rising value against a fixed threshold, and the 14B model judged it well without a plan. The plans had a weakness of their own: As sent, none of the 29 first plans recorded on the six tasks was valid, most often because a transition pointed at an ending state the plan never defined. The rules of Section~\ref{sec:repairs} raised that to 25 of 29, and the validator's messages brought the other four to a valid plan. Settling at 29/29 from 0. In 26 of the 28 successful runs, a rule had repaired at least one plan.

The time advantage arrived earlier than predicted. Writing a plan takes one long reply, so a plan run starts behind, and on a short enough loop a few quick stepwise replies could finish first. Each further check, one more 5~h step and its reading, costs stepwise operation another model reply but costs a plan almost nothing. On the threshold tasks, the median stepwise run grew from 79~s at 4 checks to 310~s at 20, while the median plan run stayed between 37 and 42~s. Where the fitted time lines of the two conditions cross, plans become the faster option. Before the runs, we had predicted from the core tasks that this would happen between 5 and 10 checks (Equation~\ref{eq:crossover}). It happened at 1.6 checks, and resampling the runs 2,000 times placed the crossing between 0.2 and 5.2 checks in 95\% of the 1,248 cases in which the lines crossed. In 545 others plans were faster throughout, and in 207 only on short loops.

One run makes this estimate less certain. The plan run that overflowed its context lost its record, so the analysis fixed before the runs entered it as zero calls and zero time. Its actual time, taken from the timestamps around it, was 640~s, the slowest of all 60 monitoring runs. We use that time above. Entered as zero, the crossing is at 4.3 checks (2.5 to 5.5). Both estimates lie below the range we had predicted, though both intervals reach its lower end. Two summaries that do not depend on a fitted line settle the question. A median is the middle of a task's five runs, so one extreme run barely moves it. On every task, including the shortest, the median plan run was faster than the median stepwise run (Figure~\ref{fig:loops}b). Table~\ref{tab:loops} counts the overflowed run at its recovered values and still favours plans in completion, model calls, time and cost.
\subsubsection{Limit Scenarios}
\label{sec:shortfalls}

A monitoring plan is a single loop with a guard. The limit scenarios were built to strain the frontier models. In each, the plan must also track something that the latest reading does not show, such as the number of running batches, a restored identifier or a count. We ran the small model on them only as a baseline for plan delegation (Section~\ref{sec:delegation}), and we did not expect it to solve them. Qwen2.5-14B solved none of the 15 runs, against 12 for Opus. In the other three, Opus gave the right answer but let the batch run past its stop. Most of the 14B runs eventually sent a valid plan, but the plans were wrong. On the snapshot scenario, none ran both continuations from the saved point. On the best-of-several scenario, two runs advanced one batch of five, and the third never named a winner. On the counted stop and the mid-run decision, the model invented values that no tool returns, and on the harvest scenario it ran the right batch to the wrong hour. The repair rules do not address errors of this kind. Planning for itself, the 14B model used 8.93 model calls per run, at \$0.0652 of GPU time.

In three further runs on the counted stop, a separate condition, we offered the model the read-only counter of Section~\ref{sec:finite}. It never used the counter, and none of the three runs succeeded. In every scenario, the errors lay in the design of the plan, so we next asked whether the small model could execute plans that a frontier model had designed.

\subsubsection{Plan Delegation}
\label{sec:delegation}

If the small model cannot write the difficult plans, a frontier model can write them once and the small model can execute them. We took the plans of Opus for the five scenarios from the evaluation records and changed one thing in each. The literal session identifiers became required parameters. We also added a copy of the mid-run plan without its recipe change, for when the recipe should stay. The small model saw three tools: \code{run\_procedure}, \code{list\_batches} and \code{observe\_batch}. It had no access to \code{run\_machine}, so it could not write plans of its own. The whole library was listed in the description of \code{run\_procedure} in every scenario, so choosing the right procedure was part of the task. The model was Qwen2.5-14B on the same GPU type and server settings as before.

The prompt of this condition contains one paragraph that instructs the model to call \code{list\_batches} when the request does not give every identifier, and never to invent one. We wrote the paragraph after a first run on these five scenarios, in which the model invented identifiers. With the original prompt, 9 of 15 runs were grounded, that is, graded correct with every procedure call using real, distinct session identifiers.

\begin{table}[t]
  \centering\footnotesize
  \setlength{\tabcolsep}{4pt}
  \caption{Executing validated plans that Claude Opus 4.8 wrote, Qwen2.5-14B solved 11 of 15 runs as grounded (9 of 15 with the first prompt), against none of 15 when it planned for itself. Qwen2.5-14B executing the validated plans of Claude Opus 4.8 on the five limit scenarios, three runs each, against the same model planning for itself, Claude Sonnet 4.6 operating stepwise without plans, and Opus with plans. Graded: the scenario's grader accepted the answer. Grounded: graded correct, and every procedure call used real, distinct session identifiers. GPU cost is run time at \$0.59 per hour; Claude cost is API cost at list price.}
  \label{tab:delegation}
  \begin{tabular}{@{}lccccccc@{}}
    \toprule
    & \multicolumn{3}{c}{14B executes Opus's plans} & 14B plans itself & Sonnet 4.6 alone & Opus \\
    \cmidrule(lr){2-4}
    Scenario & Graded & Grounded & Model calls & Completed & Completed & Completed \\
    \midrule
    Harvest at the right hour     & 3/3 & 3/3 & 2, 2, 2 & 0/3 & 3/3 & 3/3 \\
    Two futures from a snapshot   & 3/3 & 3/3 & 2, 2, 2 & 0/3 & 3/3\textsuperscript{b} & 3/3 \\
    Counted stop                  & 3/3 & 3/3 & 2, 2, 2 & 0/3 & 3/3 & 0/3\textsuperscript{c} \\
    Mid-run decision              & 2/3 & 0/3 & 3, 4, 5 & 0/3 & 0/3\textsuperscript{a} & 3/3 \\
    Best of several batches       & 2/3 & 2/3 & 5, 6, 4 & 0/3 & 3/3 & 3/3 \\
    \midrule
    All                           & 13/15 & 11/15 & 3.00 mean & 0/15 & 12/15 & 12/15 \\
    Cost per run (\$)             & \multicolumn{3}{c}{0.0101 (GPU)} & 0.0652 (GPU) & 0.0605 (API) & 0.0895 (API) \\
    \bottomrule
  \end{tabular}

  \smallskip
  \parbox{\linewidth}{\footnotesize \textsuperscript{a}Graded 1/3. In the run graded correct, Sonnet applied the higher feed for a single 0.2-hour step, so the batch finished on its default recipe. It produced 2,602~kg against the 908~kg of the correct branch, and we do not count it. \textsuperscript{b}For this scenario, Sonnet was also offered the tools to save and restore a snapshot. \textsuperscript{c}All three answers were correct, but each batch ran past 65~h.}
\end{table}

Table~\ref{tab:delegation} gives the results after we tightened the prompt. The 14B model solved 13 of 15 runs as graded, all 13 executed as asked, and 11 of 15 as grounded. The stored counted-stop plan is the one in Figure~\ref{fig:counting}b, and it stopped the batch at 65~h in all three runs. Executing a stored plan was inexpensive. The 14B model used 3.00 model calls per run, against 8.93 when it planned for itself and 2.93 for Opus, because it no longer went through repeated rejections while planning. On average a run read 38,045 input tokens and wrote 562. Its GPU time cost \$0.0101 per run, or \$0.0138 per grounded success, against \$0.0895 per run for Opus (\$0.1119 per completed run) and \$0.0605 for Sonnet.

A plan that a frontier model wrote once and the validator passed was thus executed by a model hosted on one GPU. Counting GPU run time only, and not the one-time cost of writing the stored plan, a run cost about a ninth of an Opus run. The five Opus runs that wrote the plans cost \$0.46 in total. Executing these plans, the small model was comparable to Sonnet 4.6 operating stepwise without plans, solving 11 against 12 of 15 runs. The 14B model failed mostly where it had to find identifiers itself.

%% file: p4/sections/08_cost.tex
\FloatBarrier
\subsection{Operating Cost}
\label{sec:cost}

With plans and the repair rules, Qwen2.5-14B completed every core task (Section~\ref{sec:smallcore}). Whether it is less expensive than Claude depends less on the model than on how its GPU time is paid for. A GPU that runs all day for one laboratory is idle most of the time, and idle time is what makes small models appear expensive. In practice, laboratories start a GPU when work arrives and stop it afterwards, share GPUs through a department or a university computing facility, or already own one. This subsection prices each of these arrangements against the measured Claude runs. Every number is a cost per completed task, marked as measured (from our runs and bills), published (from a public price list) or estimated (a stated rule applied to the other two).

\subsubsection{Cost Model}
\label{sec:costmodel}

Whatever the GPU, a task pays the hourly price for the share of GPU time it uses, plus its share of the start-up of the GPU it ran on. Failed tasks also cost money, so we divide by the share of tasks completed:
\begin{equation}
c = \frac{r\,H}{s}, \qquad H = \frac{1}{3600}\left(\frac{t}{g(L)} + \frac{T_{\mathrm{up}}}{B}\right).
\label{eq:cost}
\end{equation}
Here $r$ is the price of one hour of GPU time, $t$ is the duration in seconds of a task that runs alone, and $g(L)$ is the gain in throughput when $L$ tasks share the GPU. $T_{\mathrm{up}}$ is the start-up time paid each time the GPU is started, $B$ is the number of tasks served per start-up, and $s$ is the share of tasks completed. Our provider, RunPod~\mbox{\cite{runpod2026pricing}}, rents the same GPU in two tiers: secure cloud, in data centres run by its partners, and community cloud, on machines of vetted independent hosts, at a lower price. It also offers serverless workers, which start on demand and are billed per second, start-up included. A cloud instance has a list price $r$ and pays $T_{\mathrm{up}}$ at every start. A shared GPU that is already running, which we call warm, has no start-up, so $T_{\mathrm{up}} = 0$, and a GPU the laboratory already owns costs only its electricity. Table~\ref{tab:costinputs} lists every input.

\begin{table}[t]
  \centering\footnotesize
  \caption{Inputs to Equation~\ref{eq:cost}. Measured: from our runs and bills. Published: from public price lists read on 13 December 2026. Estimated: a stated rule applied to measured and published values.}
  \label{tab:costinputs}
  \begin{tabularx}{\linewidth}{@{}>{\raggedright\arraybackslash}X>{\raggedright\arraybackslash}p{4.1cm}>{\raggedright\arraybackslash}p{3.3cm}@{}}
    \toprule
    Input & Value & Source \\
    \midrule
    \multicolumn{3}{@{}l}{\emph{Measured}} \\
    Claude per core task with plans, warm prompt cache: Haiku 4.5 / Sonnet 4.6 / Opus 4.8 & \$0.0075 / \$0.0257 / \$0.0424 & 14 runs each, our tokens at list price \\
    Haiku 4.5 per routine check, warm cache & \$0.0054 & 2 runs \\
    Prompt read from Claude's cache, per request & 15,000 / 14,900 / 19,300 tokens & the same runs \\
    14B task alone on one A40 through the provider's proxy ($t$) & mean 53.4~s; routine check 9.1~s & 25 runs, tools included \\
    Sharing a GPU, $g(L)$ & simulated; within 6\% of the replay at 1, 2, 4 and 8 tasks & replay of the 25 runs \\
    Start-up of a new instance, $T_{\mathrm{up}}$ & 145~s and 259~s; we use their mean, 202~s, plus 30~s to stop & two instances, rental to ready \\
    Completed share on the core tasks, $s$ & 25 of 25 & plans with the repair rules \\
    \multicolumn{3}{@{}l}{\emph{Published}} \\
    A40 instance, secure / community cloud & \$0.59 / \$0.35 per hour & RunPod \\
    A40-class serverless worker & \$1.22 per hour, start-up billed & RunPod \\
    Other GPUs, both clouds & \$0.33 to \$4.39 per hour & RunPod \\
    University computing facility rates for the cards we compare & \$0.17 to \$2.45 per GPU-hour & five US centres \mbox{\cite{yale2026rates,mit2026rates,stanford2026rates,sdstate2026rates,cornell2026rates}} \\
    GPU memory bandwidth & 696 (A40) to 3,350~GB/s (H100 SXM) & NVIDIA \mbox{\cite{nvidia2026a40,nvidia2026h100}} \\
    A40, new & \$7,435 & retail listing \mbox{\cite{serversupply2026a40}} \\
    A40 board power & 300~W & NVIDIA \mbox{\cite{nvidia2026a40}} \\
    Network storage for the weights & \$0.07 per GB-month & RunPod \\
    Electricity, US commercial / industrial & \$0.1407 / \$0.0914 per kWh & EIA, January to September 2026 \mbox{\cite{eia2026electricity}} \\
    \multicolumn{3}{@{}l}{\emph{Estimated}} \\
    Time outside the server on a campus network & 0.8~s per request & our requests that did not stall \\
    Time on another GPU & A40 time $\times$ 696 / its bandwidth & generation reads the whole model \\
    Claude cache write, once per start-up & \$0.0172 / \$0.051 / \$0.111 & that prompt at the write price \\
    Shared GPU at cost & \$0.43 per hour & a new A40 over three years at 70\% use, plus industrial electricity \\
    GPU the laboratory owns & electricity only, 300~W while busy & commercial rate \\
    A40 bought for one workload & its price over five years, plus electricity & daily volumes in Section~\ref{sec:costmodel} \\
    \bottomrule
  \end{tabularx}
\end{table}

We price two kinds of task. A mixed task is the average over all 25 core runs, and a routine check is the task that observes a batch and reports one value. The monitoring tasks of Section~\ref{sec:loops} are longer than either. Measured one task at a time on the same instance, plans reduced their GPU cost per completed task from \$0.0444 to \$0.0102. Claude did not run these tasks, so the comparisons below use the two core workloads. A mixed task took 53.4~s on our A40, of which only part was work on the GPU (Table~\ref{tab:time}). Generating the reply took 35.2~s, at 18.0 tokens per second, and reading the new part of the prompt took 0.9~s. The tools took 0.6~s. The remaining 16.7~s passed between our machine and the server, 5.8~s per request. Our requests reached the instance through the provider's HTTP proxy. Most lost under a second in transit, but about two in five stalled for about 12~s on that path. We did not find the cause, so the cloud estimates keep the measured delay. We assume that a laboratory on the same campus as its computing facility, or with its own GPU, would not incur it. For a campus network we use 0.8~s per request, the median of the requests that did not stall, which brings a mixed task to 39.0~s.

\begin{table}[!ht]
  \centering\footnotesize
  \caption{Where the time of a task goes, on one A40 with one task at a time. Through the proxy: measured on the 25 runs from server logs, client times and tool-event timestamps. Campus network: the same, with the time outside the server set to that of the requests that did not stall (estimate).}
  \label{tab:time}
  \begin{tabular}{@{}lcccc@{}}
    \toprule
    & \multicolumn{2}{c}{Mixed core task (s)} & \multicolumn{2}{c}{Routine check (s)} \\
    \cmidrule(lr){2-3}\cmidrule(l){4-5}
    & proxy & campus & proxy & campus \\
    \midrule
    Generating the reply, on the GPU & 35.2 & 35.2 & 4.6 & 4.6 \\
    Reading the prompt, on the GPU   & 0.9  & 0.9  & 0.6 & 0.6 \\
    Outside the server               & 16.7 & 2.3  & 3.9 & 1.6 \\
    Tools                            & 0.6  & 0.6  & 0.0 & 0.0 \\
    \midrule
    One task alone, $t$              & 53.4 & 39.0 & 9.1 & 6.8 \\
    \bottomrule
  \end{tabular}
\end{table}

Only the part of the time spent on the GPU depends on the GPU. Generating a token reads the whole model from memory, so a GPU with more memory bandwidth generates faster. We scale that part by bandwidth, from 696~GB/s on the A40 to 3,350~GB/s on an H100 SXM. By this rule, an H100 SXM performs the reading and generation of a mixed task in 7.5~s instead of 36~s.

To price several tasks on one GPU, we simulate them. Each task replays its recorded requests, waits and tool calls. While $n$ tasks generate at once, each generates $1/(1 + 0.107\,(n-1))$ times as fast as it would alone. We fitted this single constant to a replay of the 25 runs, and the simulation then reproduces the replay's measured times within 6\% at one, two, four and eight concurrent tasks. Memory does not limit this range. The shared part of the prompt, 13,090 tokens of instructions and tool definitions, is stored once, and each task adds at most 4,731 tokens. A 48~GB GPU has room for about 65,600 tokens, so eleven tasks fit even if every one reaches its longest, and an 80~GB GPU fits 48. We cap every GPU at eight concurrent tasks, the most we measured.

We price four patterns of work, which are scenarios rather than measurements. An ad hoc question is one task per start-up. An hourly sweep checks a 12-vessel parallel bioreactor system every hour, 12 tasks per start-up. A shift handover summarises 30 running batches at each change of shift, 30 tasks per start-up. An overnight campaign runs one stored procedure 200 times, 200 tasks per start-up. For the purchased GPU, which costs the same every day, we assume 20 ad hoc questions, 24 hourly sweeps, three handovers or one campaign per day. Each pattern fits its time window comfortably. On a secure A40 instance, a sweep is served in 7 minutes including start-up, and the campaign in 35.

Claude is billed per token. At list price, Haiku 4.5 costs \$1 per million input tokens and \$5 per million output tokens, Sonnet 4.6 \$3 and \$15, and Opus 4.8 \$5 and \$25. Claude has no GPU to start, but it has a cache to fill. Every task sends the same long prompt of instructions and 48 tool definitions, about 15,000 tokens for Haiku 4.5. The provider keeps that prompt in a cache for five minutes and charges a tenth of the input price to read it. Writing it to a cold cache, however, costs 1.25 times the input price. The first run in each model's series found the cache partly cold, and on Haiku 4.5 it cost \$0.0168, against \$0.0054 for the same task with a warm cache. A fully cold cache adds \$0.0172 to a Haiku 4.5 task, \$0.051 to Sonnet 4.6 and \$0.111 to Opus 4.8. We charge this write once per start-up, in the same way as the 14B model pays its start-up once. An ad hoc question pays it in full, whereas in an hourly sweep each of the 12 tasks pays a twelfth. Haiku 4.5 thus costs \$0.0248 for an ad hoc mixed task and \$0.0090 per task in a sweep. Its measured average, \$0.0082, lies between the two, because our runs spread one partial write over 15 tasks. Routine checks are priced in the same way, from their own warm cost.

\subsubsection{Findings}
\label{sec:costfindings}

By our estimates, a secure instance started for 6 or more tasks is less expensive than Haiku 4.5, and a single task already makes it less expensive than Sonnet 4.6 and Opus 4.8. Sharing or reusing GPUs within a campus gives the largest margins. A facility job, a warm shared GPU or an owned GPU costs less than Haiku 4.5 on batched work by large factors, and still costs less on an ad hoc question.

\begin{figure}[t]
  \centering
  \includegraphics[width=\linewidth]{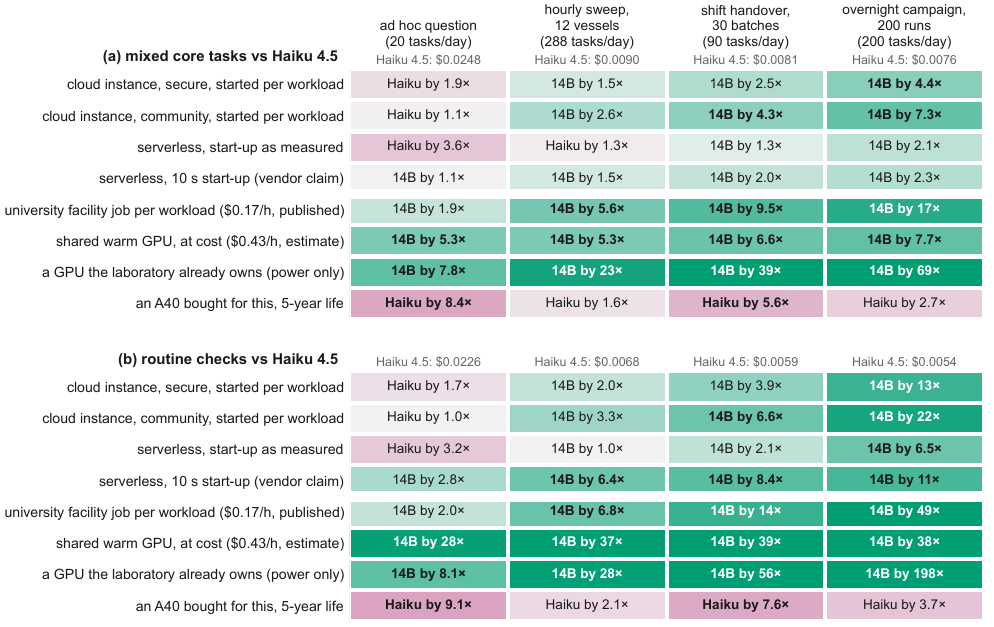}
  \caption{Where Qwen2.5-14B is less expensive than Claude Haiku 4.5, per completed task. Green: the 14B model is less expensive by the factor shown. Pink: Haiku 4.5 is less expensive. (a) Mixed core tasks. (b) Routine checks. Grey, above each column: the cost of Haiku 4.5 per task, its measured warm cost plus one cache write per start-up. Against Sonnet 4.6 on mixed tasks, each 14B factor is multiplied by 3.1 to 3.4, and against Opus 4.8 by 5.6 to 6.2, depending on the column. The 14B rows are estimates built on measured task times, the simulated sharing, the mean measured start-up of 202~s and published prices. The top four rows reach the GPU through the provider's proxy, as we measured, and the others assume a campus network. The serverless row with a 10-second start-up and the at-cost rate of the shared GPU are estimates. The purchased GPU is amortised over five years and serves only the workload in its column.}
  \label{fig:pricemap}
\end{figure}

Figure~\ref{fig:pricemap} compares each way of obtaining GPU time across the four workloads. Against Haiku 4.5 on mixed tasks (panel a), the 14B model is less expensive on every batched workload on both cloud instances. Its advantage is largest wherever someone else keeps the GPU busy or has already paid for it. On batched work, a university computing facility at the one published A40 rate, \$0.17 per GPU-hour, is 5.6 to 17 times less expensive, and a GPU the laboratory already owns 23 to 69 times. The ad hoc question is closer, because Haiku pays its whole cache write on it. On that question the 14B model costs more than Haiku 4.5 on both cloud instances and on serverless at our measured start-up, and less on a facility job, a warm shared GPU or an owned GPU. Only an A40 bought for this work alone costs more on every workload, because a single workload leaves it idle for most of its five-year life.

Panel b repeats the comparison for routine checks, the readings and reports that recur throughout a working day. The time of the 14B model per task falls from 53~s to 9.1~s, to about a sixth. The warm cost of Haiku falls by only 29\%, because re-reading the cached prompt makes up 56\% of the bill for a warm routine check. The batched advantage of the 14B model grows accordingly. An hourly sweep on a secure instance becomes 2.0 times less expensive than with Haiku 4.5, and on a warm shared GPU 37 times. The ad hoc question keeps the same pattern, and the A40 bought for this work again costs more on every workload.

\begin{figure}[tbp]
  \centering
  \includegraphics[width=\linewidth,trim=0 121 0 0,clip]{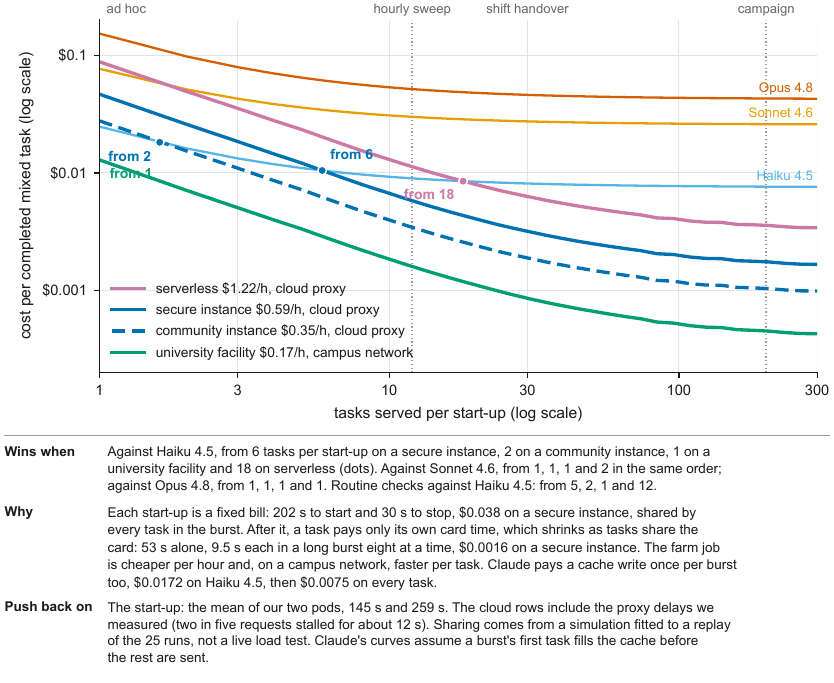}
  \caption{Cost per completed mixed task when a GPU is started for each workload. Lines: Qwen2.5-14B on an A40 at four published prices, each start-up taking 202~s plus 30~s to stop (serverless: plus a 5-second idle timeout). Cloud lines reach the GPU through the provider's proxy, and the facility line assumes a campus network. Thin curves: Claude with plans, its measured warm cost plus one cache write per start-up. Dots: the number of tasks per start-up from which each option is less expensive than Haiku 4.5. Dotted verticals mark the four workloads. All 14B values are estimates built from measured task times, the simulated sharing and the mean measured start-up.}
  \label{fig:priceburst}
\end{figure}

\begin{figure}[tbp]
  \centering
  \includegraphics[width=\linewidth,trim=0 138 0 0,clip]{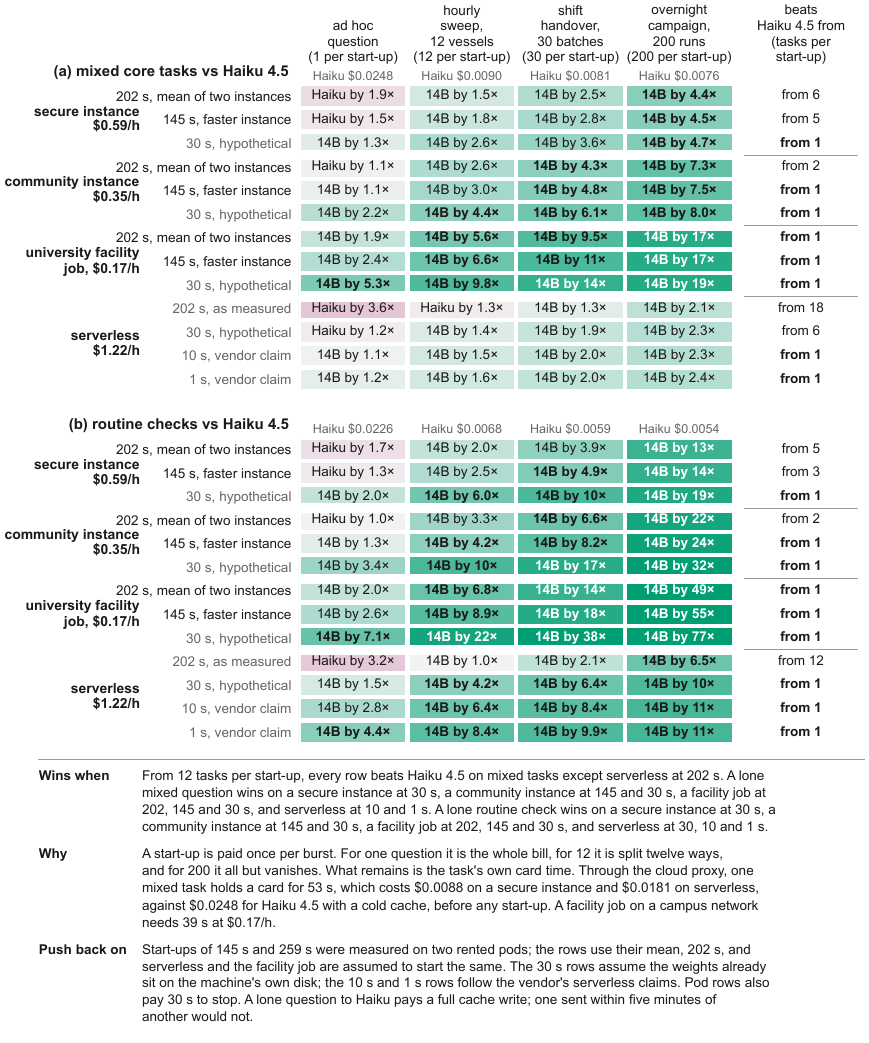}
  \caption{The start-per-workload rows of Figure~\ref{fig:pricemap} with shorter start-ups. Start-ups of 145 and 259~s were measured on two rented instances; the rows use their mean and the faster one, and the serverless and facility rows assume the same. The 30-second rows are hypothetical, and the 10- and 1-second rows follow the vendor's serverless claims. Instance and facility rows add 30~s to stop, and serverless rows a 5-second idle timeout. The facility rows assume a campus network. Grey: the cost of Haiku 4.5 per task, as in Figure~\ref{fig:pricemap}. Right column: the smallest number of tasks per start-up at which the 14B model is less expensive than Haiku 4.5. All cells are estimates built on measured task times.}
  \label{fig:pricestart}
\end{figure}

Starting an instance for each workload avoids idle time, but every start-up is billed (Figure~\ref{fig:priceburst}). On a secure instance, 202~s of start-up and 30~s to stop cost \$0.038, whether the start-up serves one task or two hundred. Spread over $B$ tasks, this fixed cost shrinks as $1/B$. What remains is the task's own GPU time, which falls as tasks share the GPU. In a long series, eight at a time, each mixed task holds the GPU for 9.5~s, which costs \$0.0016. Claude's cache write, \$0.0172 on Haiku 4.5, is also a fixed cost and shrinks in the same way, but Claude then charges its warm cost of \$0.0075 on every task. Above some number of tasks per start-up, the 14B model is therefore less expensive.

On a secure instance at \$0.59 per hour, that number is 6 tasks against Haiku 4.5. Against Sonnet 4.6 and Opus 4.8 a single task suffices, because their cache writes cost \$0.051 and \$0.111. A community instance needs 2 tasks to cost less than Haiku 4.5, and a university facility job costs less from the first. For routine checks the secure instance needs 5, because the time of the 14B model falls further than the cost of Haiku. An hourly sweep costs \$0.0058 per task on the secure instance, 1.5 times less than the \$0.0090 of Haiku, and \$0.0034 on the community instance, 2.6 times less. An overnight campaign of 200 runs costs \$0.0018 and \$0.0010, against \$0.0076 for Haiku. Serverless workers are designed for this pattern, but their hourly price is twice that of an instance, and they also bill the start-up. They need 18 tasks per start-up to cost less than Haiku 4.5, so with our start-up they cost more on the hourly sweep, at \$0.0113 per task.

Start-up dominates the cost of a small workload, so we also examine shorter ones. The provider states that cached models start in seconds rather than minutes and claims start-ups under 200~ms for its serverless product~\mbox{\cite{runpod2026cached,runpod2026serverless}}. We did not measure either. Figure~\ref{fig:pricestart} recomputes the start-per-workload rows of Figure~\ref{fig:pricemap} for shorter start-ups, from our measured instances down to the vendor's claims. At 12 tasks per start-up, every row except serverless at 202~s costs less than Haiku 4.5 on mixed tasks. With a 30-second start-up, the instances and the facility job cost 2.6 to 9.8 times less on the hourly sweep.

The ad hoc question is where start-up decides the outcome. Through the proxy, an ad hoc mixed task holds a GPU for 53~s. That costs \$0.0088 on a secure instance and \$0.0181 on serverless before any start-up is paid, against \$0.0248 for Haiku 4.5 including its cache write. The 14B model can afford a start-up, but not ours on a cloud GPU. At 202~s every cloud row costs more than Haiku 4.5 on the ad hoc question. At a 30-second start-up, every instance and facility row costs less on an ad hoc mixed task. A community instance also costs less at 145~s, a facility job at 202 and 145~s, and serverless only at 10 and 1~s. Routine checks are short, so serverless also costs less on them at 30~s. There is a physical limit to start-up as well. Reading the 29.5~GB of 16-bit weights from network storage, at the 200 to 400~MB/s the provider states, takes 74 to 148~s on its own. The 30-second rows assume that the weights already reside on the machine's local disk. Ten-second start-ups require a worker that has kept the weights in memory, or a quantized version of the model. Keeping the weights on network storage costs \$0.068 per day at the published price.

%% file: p4/sections/09_dts.tex
\section{Discussion: Implications for Regulated Manufacturing}
\label{sec:dts}

A plan in our language exists before it runs. A stepwise agent's procedure unfolds one decision at a time, whereas a plan can be read, checked and tested in advance, and then executed by code without the model that wrote it. It can therefore be handled like any other operating procedure. The simulator is fast enough to test one on hundreds of scenarios.

In a regulated plant, one way to arrange these steps is a workflow we call Draft, Test, Sign. An engineer states the goal and the pass and fail rules, and a model drafts the procedure in the plan language. The validator rejects malformed drafts. The procedure then runs on the simulator against sealed scenarios, which neither the model nor whoever revises the draft has seen. Only the name of a failed rule is returned. Finally, the preparer and the quality unit sign, and the executor runs the signed procedure unchanged, with no language model involved. The drafting, the validator and the simulator exist today; the sealed test runner and the signatures do not.

The signing step mirrors an existing control. EU GMP Part II requires master production instructions to be ``prepared, dated, and signed by one person and independently checked, dated, and signed by a person in the quality unit(s)'' (6.40)~\cite{ec2014partII}. Treated as such an instruction, a model-drafted procedure would fall under the same control. The draft Annex 22 keeps language models out of critical GMP applications~\cite{ec2025annex22}, so the workflow fits process development first. We claim no regulatory compliance for any part of the system, and any use under good manufacturing practice would require review by qualified regulatory, quality and legal staff.

%% file: p4/sections/10_limitations.tex
\section{Limitations}
\label{sec:limitations}

The plan layer and our evaluation of it have several limitations. We describe them below.

Our samples are small in some tests due to time and budget constraints. Each Claude model ran each core task three times per condition, Qwen2.5-14B five times and Qwen2.5-7B three to five times, each limit scenario was attempted three times, and each monitoring task was run five times per condition. The larger effects do not depend on single runs. Examples are the reduction in model calls for the Claude models, the gap between 0 and 11 of 15 on the limit scenarios, and the gap between 16 and 28 of 30 on the monitoring tasks. More repetitions would narrow the intervals on the smaller ones.

All tasks come from one simulated process. The plan language, the validator and the executor contain nothing specific to fermentation, and the 48 tools are ordinary operations on a stateful system. We have nevertheless not shown that the results carry over to other domains, other tool sets or other model families. Running the same harness on a second simulator would test the generality of the results, and of the repair rules in particular.

The graders check the answer, but only some also check the procedure. The monitoring grader checks the hour at which the agent's batch stopped and any control settings that the task did not ask for, and plan delegation counts a run as grounded only if every call used real identifiers. On the core tasks and the limit scenarios, we accepted correct final answers for speed and audited the trajectories of key runs by hand.

Some choices were made after seeing data. The repair rules and plan checks were designed from failed small-model plans. The plan-delegation prompt was revised after a first run on the same five scenarios, and we report the results before and after. The stepwise condition for Haiku and Sonnet was re-run after a correction to its wording.

The cost estimates of Section~\ref{sec:cost} rest on measured task times and on published prices at one date. The delay on the provider's proxy remained unexplained, the start-up time was measured on only two instances, and the shorter start-ups are based on vendor claims. We did not experiment with alternate configurations to see if those claims are realistic.

Finally, the guarantee of finite control concerns the plan language. The simulator keeps state of its own, and we have not shown that no combination of the 48 tools could act as a counter. The guarantee therefore covers the plans, not the system they act on.

%% file: p4/sections/11_conclusion.tex
\section{Conclusion}
\label{sec:conclusion}

In this work, we presented a plan layer in which a language model writes its procedure as a state machine with finite control. A validator checks the plan before any tool runs, and code executes it. Plans cut the model calls of frontier models without loss of task completion, and they make Qwen2.5-14B, served on one GPU, a viable operator for the operating and monitoring tasks we tested. With four repair rules applied in code, it completed every everyday operating task at a lower run-time cost per completed task than any Claude model operating stepwise. On monitoring tasks fixed in advance, plans raised its completion from 16 to 28 of 30, because each comparison with a stop condition became a guard that code evaluates. Qwen2.5-7B did not benefit. On the limit scenarios, which were built to strain the frontier models, the 14B model could not write its own plans. It executed plans that Opus had written once, however, solving 11 of 15 runs (9 with our first prompt) at about a ninth of the cost of an Opus run, not counting the cost of writing them.

Finite control keeps structural questions about a plan decidable, and a running count can still be read from an aggregate that the simulator keeps. We plan to study how much of the daily work of a process a library of frontier-written procedures can cover, and whether the repair rules transfer to other model families. Whether a simpler plan language or a different prompt would help a 7B model remains open. A further question is whether a type system over tool results, with every field declared, would let the validator check each reference in a plan before it runs.